%% file: main.tex
\documentclass[letterpaper]{article} %
\usepackage{aaai2027}  %
\usepackage[hyphens]{url}  %
\usepackage{graphicx} %
\usepackage{natbib}  %
\usepackage{caption} %
\usepackage{algorithm}
\usepackage[noend]{algorithmic}
\usepackage{dsfont}
\usepackage{newfloat}
\usepackage{listings}
\DeclareCaptionStyle{ruled}{labelfont=normalfont,labelsep=colon,strut=off} %
\floatstyle{ruled}
\newfloat{listing}{tb}{lst}{}
\floatname{listing}{Listing}

\usepackage{booktabs}

\usepackage{amsmath,amsfonts}
\usepackage{amssymb}
\usepackage{mathtools}
\usepackage{amsthm}
\usepackage{array}
\usepackage{multirow}
\usepackage{tabularx}
\usepackage{makecell}
\usepackage{bm}  
\theoremstyle{plain}
\newtheorem{theorem}{Theorem}[section]
\newtheorem{proposition}[theorem]{Proposition}
\newtheorem{lemma}[theorem]{Lemma}
\newtheorem{corollary}[theorem]{Corollary}
\theoremstyle{definition}
\newtheorem{definition}[theorem]{Definition}

\theoremstyle{remark}
\newtheorem{remark}[theorem]{Remark}
\renewcommand{\epsilon}{\varepsilon}

\makeatletter
\providecommand{\autoref}[1]{%
  \begingroup
  \def\autoref@label{#1}%
  \expandafter\autoref@dispatch#1:\@nil
  \endgroup
}
\def\autoref@dispatch#1:#2\@nil{%
  \def\autoref@prefix{#1}%
  \def\autoref@name{}%
  \def\autoref@sec{sec}%
  \def\autoref@alg{alg}%
  \def\autoref@lem{lem}%
  \def\autoref@thm{thm}%
  \def\autoref@cor{cor}%
  \def\autoref@prop{prop}%
  \def\autoref@eq{eq}%
  \ifx\autoref@prefix\autoref@sec\def\autoref@name{Section}\fi
  \ifx\autoref@prefix\autoref@alg\def\autoref@name{Algorithm}\fi
  \ifx\autoref@prefix\autoref@lem\def\autoref@name{Lemma}\fi
  \ifx\autoref@prefix\autoref@thm\def\autoref@name{Theorem}\fi
  \ifx\autoref@prefix\autoref@cor\def\autoref@name{Corollary}\fi
  \ifx\autoref@prefix\autoref@prop\def\autoref@name{Proposition}\fi
  \ifx\autoref@prefix\autoref@eq\def\autoref@name{Equation}\fi
  \ifx\autoref@name\@empty\else\autoref@name~\fi
  \csname ref\endcsname{\autoref@label}%
}
\makeatother

\usepackage{comment}

\newcommand{\obj}{\texttt{Obj}}
\newcommand{\opt}{\texttt{OPT}}

\title{Fair Top-List Aggregation via Algebraic Methods}
\author {
    Diptarka Chakraborty,
    Cuong Le,
    Alvin Hong Yao Yan \corresponding
}
\affiliations {
    National University of Singapore\\
    diptarka@nus.edu.sg, e1583414@u.nus.edu, alviny@u.nus.edu
}

\begin{document}

\maketitle

\begin{abstract}
Rank aggregation combines multiple, possibly incomplete, input rankings into a single consensus ranking. In high-stakes applications, the aggregate must also ensure fairness -- adequate representation of protected groups in top positions. We study fair top-list aggregation, where each input ranks only a subset of the candidates, and the output is a ranking that satisfies \emph{top-$k$ fairness} or even the stronger \emph{$b$-strict fairness} constraints. Under the Spearman footrule distance, the problem is NP-hard even for full-ranking inputs when the number of protected groups is arbitrary. However, the number of protected groups is usually small, often constant.

We design a randomized exact polynomial-time algorithm for any constant number of groups that not only supports top-$k$ fairness but also extends to $b$-strict fairness for constant $b$. Previously, only a $3$-factor guarantee was known for top-list inputs [NeurIPS'22], while a $2$-approximation was available only for full-ranking inputs under top-$k$ fairness [ICML'26]. At the heart of our algorithm is a novel algebraic framework that, to the best of our knowledge, constitutes the first use of algebraic techniques for fair aggregation. It encodes assignment costs and group representations through a determinant-based generating function and combines randomized coefficient testing with self-reduction to recover an optimal fair ranking. It also yields a $2$-approximation under Kendall-tau, improving upon the previous $2.881$-factor bound known for full-rankings [IJCAI'25]. Finally, for an arbitrary number of groups, we develop the first additive approximation algorithm based on a coarse partition of the output positions. For every fixed $\varepsilon>0$ and $b$, it achieves an additive approximation of $\varepsilon nd^2$, where $n$ is the number of input lists and $d$ is the number of candidates.
\end{abstract}

\section{Introduction}

\input{sections/intro}

\input{sections/preliminaries}

\input{sections/top-k-fair}

\input{sections/strict-fairness}
\input{sections/kendall-tau}
\input{sections/additive-approx}

\input{sections/top-list-output}

\section{Conclusion}
\label{sec:conclusion}

We initiate the study of fair rank aggregation from top-list inputs, in which observations may rank only subsets of the candidates, and the output must be a fair full (or top) ranking. For a constant number of groups, we develop algebraic algorithms that exactly optimize generalized Spearman footrule under both top-$k$ and $b$-strict fairness, and then extend the approach to obtain $2$-approximations for generalized Kendall-tau. We also obtain an additive approximation for an arbitrary number of groups for generalized Spearman footrule.

Obtaining PTASs for fair aggregation under either the Spearman footrule or Kendall tau, for an arbitrary number of groups and even under top-$k$ fairness, is an intriguing open research direction. Our additive-approximation algorithm is, in fact, designed with this goal in mind -- the PTAS for many unconstrained aggregation problems relies on precisely such a building block, and Theorem~\ref{thm:additive-approx} provides its fair analog. It would also be interesting to extend the framework to overlapping or group-oblivious settings.

\paragraph*{Acknowledgments}Diptarka Chakraborty was supported in part by a Google South \& South-East Asia Research Award. 

\bibliography{aaai2027}

\clearpage
\appendix

\input{sections/appendix}

\end{document}

%% file: sections/intro.tex
Combining several, possibly conflicting, rankings into a single representative ordering is the task of \emph{rank aggregation}. It provides a common abstraction for consensus among voters, experts, algorithms, or data sources, with applications to metasearch, recommendation, voting, hiring, and related selection problems~\cite{dwork2001,fagin2003efficient,gleich2011,azari2013,li2017efficient}. Classical models often assume complete rankings, but in practice, inputs are frequently partial -- committees report shortlists, search engines return only top results, and recommender systems observe preferences over a small portion of a catalog. Such omissions usually reflect limited attention or information rather than the absence of candidates, making aggregation from top lists both natural and important~\cite{fagin2003efficient,kumar2010generalized}.

Originating in the work of Borda and Condorcet~\cite{borda1781memoire,de2014essai}, rank aggregation is commonly formulated as minimizing total disagreement between an output ranking and the inputs. Two standard measures are \emph{Spearman footrule} and \emph{Kendall-tau}. Spearman footrule is the $L_1$ distance between rank vectors and measures total positional displacement~\cite{spearman1904proof,spearman1906footrule}. It is widely used in databases, ranked-data analysis, metasearch, learning to rank, web search, genomics, and social choice~\cite{fagin2003efficient,marden1996analyzing,aslam2001models,liu2009learning,dwork2001,pihur2009rankaggreg,balinski2011majority}. Aggregate footrule minimization is polynomial-time solvable for both full rankings and top lists~\cite{Dwork2002RankAR}. Kendall-tau instead counts pairwise order reversals and supports classical principles such as neutrality, consistency, and the extended Condorcet property~\cite{kemeny1959,young1988}. Exact aggregation under Kendall-tau (also known as \emph{Kemeny rank aggregation}) is NP-hard even for four full rankings~\cite{dwork2001}, although polynomial-time approximation schemes (PTAS) are known for full rankings~\cite{kenyon2007rank} and top lists~\cite{mathieu2020aggregate}. %

Unconstrained aggregation, however, may be unsuitable when rank determines access to scarce opportunities. An aggregate can closely reflect the inputs yet systematically place historically disadvantaged groups in low-visibility or low-resource positions. This is especially consequential in admissions, employment, credit, scholarships, and emergency allocation, where biases involving race, gender, caste, or other sensitive attributes may persist through the aggregation process~\cite{kay2015unequal,costello2016views,bolukbasi2016man}. Related representational disparities are addressed by reservation policies in India~\cite{borooah2010social}, affirmative action in South Africa~\cite{burger2010affirmative,thaver2017affirmative}, and gender requirements for political candidates in Spain~\cite{verge2010gendering}.

Proportional fairness addresses this concern by requiring representation of protected groups. In rank aggregation, it was introduced by~\citet{wei2022rank,chakraborty2022}, building on the general notion of proportionate fairness~\cite{baruah1996proportionate}. Under \emph{top-$k$ fairness}, prescribed lower and upper bounds apply to group representation within the first $k$ positions, preventing both underrepresentation and excessive dominance. \emph{Strict fairness} imposes analogous constraints at multiple designated prefixes and is appropriate for staged decisions, such as offers followed by waitlists. Formal definitions appear in Section~\ref{sec:preliminaries}.

We study fair aggregation when the inputs are top-lists over a common candidate set, and the output is a ranking that satisfies top-$k$ or strict-fairness constraints while minimizing the total distance to the inputs. Although top-list aggregation is well studied in the absence of fairness, existing fair aggregation work has largely assumed complete inputs. Existing fair aggregation frameworks proposed by~\citet{wei2022rank,chakraborty2022} nevertheless provide an immediate baseline for the Spearman footrule: first aggregate the inputs (without considering fairness constraints) and then find its closest fair ranking using~\cite{celis2018ranking}. %
Combined with the triangle inequality, this two-stage template yields a $3$-approximation. However, this strategy does not extend to Kendall-tau; see discussion in Appendix.%

Sharper guarantees are known for full-ranking inputs. Under top-$k$ fairness, Kendall-tau admits a $(2+\varepsilon)$-approximation with runtime exponentially dependent on $1/\varepsilon$~\cite{ijcai2025p38}, while Spearman footrule admits a $2$-approximation~\cite{chakraborty2026fairness}. Strict fairness is more challenging: Kendall-tau has a $2.881$-approximation for a slightly weaker \emph{block fairness}~\cite{ijcai2025p38}, whereas the general $3$-approximation remains the best known for Spearman footrule. Partial top-lists therefore create a notable gap between strong unconstrained guarantees and the generic $3$-factor under fairness. Closing this gap for both top-$k$ and strict fairness is a central theme of this work.

\noindent \textbf{Our Contribution.}
We first consider fair top-list aggregation under the Spearman footrule distance with top-$k$ fairness; see Section~\ref{sec:preliminaries}. The problem is NP-hard even in the restricted setting where every input is a full ranking~\citep{chakraborty2026fairness}. More precisely, they establish hardness for a general variant -- \emph{fair colorful weighted perfect matching} problem. We observe that their reduction, together with an additional argument, also establishes the claimed hardness of fair rank aggregation under the Spearman footrule; for completeness, we provide the details in the Appendix. The reduction requires the number of groups to be part of the input. In many practical applications, however, the number of groups is small and can reasonably be treated as a constant, e.g., see~\cite{chierichetti2017fair, chakraborty2022, molina2022bounding}. This leads to the following natural question: \emph{Does fair rank aggregation admit an efficient exact algorithm when the number of groups is constant?}

Our first result answers this question affirmatively. In particular, we show that fair top-list aggregation is polynomial-time solvable for any fixed number of groups. Before stating our result, we note that, since our inputs are top lists rather than full rankings, we use a generalized version of the Spearman footrule defined over top lists, as in~\cite{fagin2003comparing, chakraborty2026fairness} (see Section~\ref{sec:preliminaries}). %

\begin{theorem}[Informal]
    \label{thm:fair-top-k-SF}
    For any fixed number of groups, there is a randomized polynomial-time algorithm that, with high probability, computes an optimal solution to fair top-list aggregation under the Spearman footrule distance with top-$k$ fairness.
\end{theorem}

Fair rank aggregation with full input rankings is a special case of fair top-list aggregation. Consequently,~\autoref{thm:fair-top-k-SF} also gives an exact algorithm for this setting, improving upon the previously known $2$-approximation~\citep{chakraborty2026fairness}. For arbitrary top-list inputs, it improves upon the $3$-factor guarantee implied from~\cite{chakraborty2022}. Although their result is stated explicitly only for full input rankings, a similar analysis extends to top-list inputs; we include the details in the Appendix.

Technically, we begin by formulating the Spearman footrule objective as a minimum-cost assignment of candidates to output positions, thereby obtaining a weighted bipartite perfect-matching instance. Although the standard bipartite perfect-matching polytope is integral, intersecting it with the fairness constraints may introduce fractional vertices, causing the natural LP relaxation to have fractional optima; see the Appendix for the non-integrality of the natural LP relaxation. We therefore develop a new algebraic framework that generalizes the techniques for exact matching~\cite{lovasz1979determinants,mulmuley1987matching, camerini1992random}. Whereas the technique was originally designed to prescribe the number of selected edges from a single class, our framework simultaneously enforces prescribed counts across $g$ edge classes.
In particular, we construct a determinant-based generating function in which one variable tracks the total assignment cost, while additional variables record the representation of every group in the fairness prefix. Edge-specific variables distinguish different assignments and prevent cancellations after random evaluation of the determinant polynomial. This allows us to test for a prescribed cost and group representation with one-sided error using the Schwartz-Zippel lemma~\cite{zippel1979probabilistic}. Finally, we examine objective values and feasible count vectors in increasing order and use a self-reduction to recover an optimal fair ranking. %
Our approach introduces a new algorithmic toolkit for enforcing representation constraints within ranking problems.

The same algebraic framework extends to the stronger notion of \emph{$b$-strict fairness}; see Definition~\ref{def:strict-fair}. For each group and each of the $b$ constrained prefix boundaries, we introduce a separate counting variable. Every monomial in the resulting determinant polynomial therefore records the complete representation profile across all constrained prefixes. Then, by applying a similar randomized approach as before, we obtain the following extension.%

\begin{theorem}[Informal]
    \label{thm:fair-strict-SF}
    For any fixed positive integer $b$ and any fixed number of groups, there is a randomized polynomial-time algorithm that, with high probability, computes an optimal solution to fair top-list aggregation under the Spearman footrule distance with $b$-strict fairness.
\end{theorem}

Both exact algorithms extend to the weighted setting in which the input top-lists are assigned polynomially bounded weights. We further highlight that our result holds even if one wants to output a top-$k'$ aggregate list (for some $k' \le d$) instead of a full ranking over $d$ candidates.

We next consider fair top-list aggregation under the Kendall-tau distance. For full rankings, Spearman footrule and Kendall-tau are equivalent up to a factor of two~\cite{diaconis1977spearman}; however, this relationship does not extend directly to their standard generalizations for top lists. To address this, we consider a linear extension-based variant of Spearman footrule and show that the guarantees of~\autoref{thm:fair-top-k-SF} and~\autoref{thm:fair-strict-SF} continue to hold for this variant. Notably, the previously known $3$-approximation framework does not extend to the extension-based distance;  we discuss this limitation in the Appendix. Our algebraic approach, however, applies with a small modification. We then establish a factor-two relationship between this extension-based Spearman footrule and the generalized Kendall-tau distance used in prior work on top-list aggregation~\cite{ailon2010aggregation,mathieu2020aggregate}. This yields $2$-approximation algorithms for fair top-list aggregation under generalized Kendall-tau, for both top-$k$ fairness and $b$-strict fairness. Note that the fair top-list aggregation under Kendall-tau is NP-hard even for one group (i.e., in the unconstrained setting). Table~\ref{tab:result-comparison} summarizes comparison with the state of the art.

\newcommand{\previouscell}[3]{%
    \makecell[c]{%
        #1\\[-1pt]
        {\tiny #2\ [#3]}%
    }%
}

\newcommand{\ourscell}[2]{%
    {\scriptsize\textbf{#1} (Thm.~\ref{#2})}%
}

\begin{table*}[t]
\centering
\footnotesize
\renewcommand{\arraystretch}{0.8}
\setlength{\tabcolsep}{2pt}

\begin{tabularx}{\textwidth}{
    |>{\raggedright\arraybackslash}p{0.078\textwidth}
    |>{\centering\arraybackslash}p{0.052\textwidth}
    |>{\centering\arraybackslash}X
    |>{\centering\arraybackslash}X
    |>{\centering\arraybackslash}X
    |>{\centering\arraybackslash}X|
}
\hline

\multicolumn{2}{|c|}{}
&
\multicolumn{2}{c|}{\textbf{Top-List Inputs}}
&
\multicolumn{2}{c|}{\textbf{Full-Ranking Inputs}}
\\
\cline{3-6}

\multicolumn{1}{|c|}{\textbf{Metric}}
&
\textbf{Result}
&
\textbf{Top-\(k\) Fair}
&
\textbf{\(b\)-Strict Fair}
&
\textbf{Top-\(k\) Fair}
&
\textbf{\(b\)-Strict Fair}
\\
\hline

\multirow{2}{0.078\textwidth}{%
    \raggedright Spearman\\footrule
}
&
Prior
&
\previouscell
    {\(3\)}
    {\citep{chakraborty2022}}
    {NeurIPS'22}
&
\previouscell
    {\(3\)}
    {\citep{chakraborty2022}}
    {NeurIPS'22}
&
\previouscell
    {\(2\)}
    {\citep{chakraborty2026fairness}}
    {ICML'26}
&
\previouscell
    {\(3\)}
    {\citep{chakraborty2022}}
    {NeurIPS'22}
\\
\cline{2-6}

&
Ours
&
\textbf{Exact} (Thm.~\ref{thm:fair-top-k-SF})
&
\textbf{Exact} (Thm.~\ref{thm:fair-strict-SF})
&
\textbf{Exact} (Thm.~\ref{thm:fair-top-k-SF})
&
\textbf{Exact} (Thm.~\ref{thm:fair-strict-SF})
\\
\hline

\multirow{2}{0.078\textwidth}{%
    \raggedright Kendall--\\tau
}
&
Prior
&--
&--
&
\previouscell
    {\(2+\varepsilon\)}
    {\citep{ijcai2025p38}}
    {IJCAI'25}
&
\previouscell
    {\(2.881 ^\ast\)}
    {\citep{ijcai2025p38}}
    {IJCAI'25}
\\
\cline{2-6}

&
Ours
&
\(\mathbf{2}\) (Thm.~\ref{thm:exact-KT})
&
\(\mathbf{2}\) (Thm.~\ref{thm:b-strict-KT})
&
\(\mathbf{2}\) (Thm.~\ref{thm:exact-KT})
&
\(\mathbf{2}\) (Thm.~\ref{thm:b-strict-KT})
\\
\hline

\end{tabularx}

\caption{Comparison of approximation guarantees for fair rank aggregation with constant numbers of groups and constrained prefixes. The result marked-\(\ast\) is not for general \(b\)-strict-fairness, rather for a related (weaker) block fairness.}
\label{tab:result-comparison}
\end{table*}

Finally, we allow the number of groups to be arbitrary. In this regime, exact optimization is NP-hard for Spearman footrule, and we instead develop the first additive approximation algorithms for $b$-strict fairness (and, as a corollary, for top-$k$ fairness).

\begin{theorem}[Informal]
    \label{thm:additive-approx}
    For every fixed integer $b>0$ and every $\varepsilon>0$, there is an algorithm for fair top-list aggregation under the Spearman footrule distance with $b$-strict fairness that runs in time $d^{O(b+1/\varepsilon)}\operatorname{poly}(d,n,g)$ and returns a fair ranking $\widehat{\sigma}$ satisfying
    \(
        \obj(\widehat{\sigma})
        \leq \opt+\varepsilon nd^2,
    \)
    where $d$ is the number of candidates (partitioned into $g$ groups) and $n$ is the number of input top-lists.
\end{theorem}
The above result immediately implies an $(1+\varepsilon)$-approximation in time $d^{O(b + 1/ c\epsilon)} \operatorname{poly}(d, n, g)$ whenever the optimum objective is at least $c\cdot nd^2$, even for some arbitrary small constant $c>0$. It is worth highlighting that the problem remains NP-hard even in this regime, as implied by the current reduction; see the discussion in the Appendix.

Our algorithm partitions the output positions into $O(b+1/\varepsilon)$ consecutive coarse intervals, each of diameter at most $\varepsilon d$, while ensuring that every fairness-prefix boundary is also an interval boundary. For each group and each possible vector specifying how many of its candidates are assigned to every interval, we compute an optimal assignment using a minimum-cost-flow formulation. A dynamic program then combines these group-level solutions while enforcing the interval capacities and all $b$-strict fairness constraints. After obtaining an optimal coarse assignment, we place candidates at exact positions within each interval using minimum-cost perfect matching. Since the placement costs are Lipschitz with respect to position, this refinement increases the objective by at most $\varepsilon nd^2$, yielding the stated additive guarantee. Again, the result directly extends to a general weighted setting with polynomially bounded weights.

\section{Related Works}
\label{sec:intro-related}
\noindent \textbf{Classical and partial rank aggregation. }
The standard rank aggregation formalizes consensus as a median problem in a space of permutations and has been studied under Kendall-tau, Spearman footrule, Ulam, and related distances~\cite{kemeny1959,young1988,young1978,dwork2001,ailon2008}.  The literature also considers incomplete lists, motivated in part by search and data-integration settings in which only leading items are returned~\cite{fagin2003efficient,kumar2010generalized}.  For Kendall-tau, a $(1+\varepsilon)$-approximation is known for every fixed $\varepsilon>0$~\cite{kenyon2007rank}; footrule aggregation of complete rankings (and top-lists) is exactly solvable in polynomial time~\cite{Dwork2002RankAR}.  For Ulam distance, the current approximation factor is $1.968$~\cite{chakraborty2021approximating,chakraborty2023clustering,CarmelDN26}.

\noindent \textbf{Fair aggregation and fair ranking.}
Proportional constraints were introduced into rank aggregation in~\cite{wei2022rank,chakraborty2022}.  For top-$k$ fairness, subsequent algorithms obtain a $(2+\varepsilon)$ approximation under Kendall-tau~\cite{ijcai2025p38}, a factor of $2$ under footrule~\cite{chakraborty2026fairness}, and a ratio slightly below $3$ under Ulam distance when the number of protected groups is constant~\cite{chakraborty2022}.  The general framework of~\cite{chakraborty2022} yields a factor of $3$ for strict fairness constraints, even when the number of constrained prefixes is constant -- in fact, for the Kendall-tau metric, ~\citet{chakraborty2022} provides a $3$-approximation only for a variant of strict fairness, namely \emph{block fairness}.  Different representational criteria have also been proposed, including top-$k$ and pairwise statistical parity~\cite{kuhlman2020rank}; their guarantees are not equivalent to proportional representation, as discussed in~\cite{wei2022rank}.

A related line of work modifies a single ranking rather than reconciling several inputs.  Closest-fair-ranking algorithms seek a feasible order of minimum distance from a given ranking and have been studied for objectives including footrule, Bradley--Terry, and DCG~\cite{celis2018ranking}.  Robust variants consider settings where protected attributes are unavailable~\cite{kliachkin2024fairness}.  These procedures are useful ingredients for aggregation, but a pipeline that first computes an unconstrained consensus and only afterward repairs its representation provides no better than a factor-$3$ guarantee in general~\cite{chakraborty2022}.

A parallel line of work studies axiomatic notions of proportional representation of voters’ preferences in rankings~\cite{skowron2017proportional, 10.1145/3670865.3673521, aziz2025committee, lederer2026proportional, aziz2026generalized}. These voter-based notions are distinct from our fairness requirements, which impose prefix quotas on externally specified protected groups of candidates.

\noindent \textbf{Fairness in clustering. }
The rank aggregation, viewed as an optimization problem, is a $1$-median task and is therefore related to constrained clustering.  The surrounding literature covers %
representation-aware cluster assignments~\cite{bera2019fair,bercea2019cost}, proportional formulations~\cite{ChenFLM19}, and fair versions of $k$-clustering~\cite{chierichetti2017fair,HuangJV19}.  Related results address consensus clustering~\cite{ChakrabortyCDNN25,abs-2511-11539,chakraborty2026generic}; a separate body of work incorporates fairness into correlation clustering~\cite{pmlr-v108-ahmadian20a,ahmadian2023improved,abs-2511-11539}.  However, the fairness notion considered in the rank aggregation literature differs from that in problems involving general metric spaces.

%% file: sections/preliminaries.tex
\section{Preliminaries}
\label{sec:preliminaries}

For an integer $d\ge 1$, let $[d]$ denote the set $\{1,\ldots,d\}$.  Let $S_d$ denote the set of all full rankings (permutations) over the candidate set $[d]$. For $\sigma\in S_d$, let $\sigma(a)$ denote the rank/position of candidate $a$ in $\sigma$.  The candidates are partitioned into (disjoint) groups $G_1,\ldots, G_g$. For any integer $k \ge 1$, a \emph{top-$k$ list} (or \emph{top-$k$ ranking}) $\pi$ is a ranking (permutation) over a subset $D_{\pi}\subseteq [d]$ of size $k$. When $k=d$, we refer to it as a full ranking. Throughout the paper, we use standard notions and terminologies from abstract algebra, specifically related to finite fields and polynomial rings; for that, we refer to any standard textbook (e.g.,~\citealt{dummit2003abstract}).

\noindent \textbf{Fair ranking. }
We now formally define the notions of fairness considered in this paper.
\begin{definition}[Top-$k$ Fair Ranking]
    \label{def:fair-ranking}
    Consider a partitioning of the candidate set $[d]$ into $g$ disjoint groups $G_1,\cdots, G_g$, and for each group $G_i$, $i \in [g]$, let $\ell_i,u_i \in \mathbb{N}$ be the corresponding lower and upper bound parameters. For $\bm{\ell} = \left( \ell_1,\cdots,\ell_g \right)$, $\bm{u} = \left( u_1,\cdots,u_g \right)$, and $k \le d$, a ranking $\pi \in S_d$ is called \emph{$(\bm{\ell},\bm{u})$-top-$k$-fair} if, for each group $G_i$:
    \begin{itemize}
        \item \textit{Minority Protection}: the top-$k$ positions of $\pi$ contain at least $\ell_i$ candidates from $G_i$, and
        \item \textit{Restricted Dominance}: the top-$k$ positions of $\pi$ contain at most $u_i$ candidates from $G_i$.
    \end{itemize}
\end{definition}

The above fairness definition naturally extends to a top-$k'$ list $\pi$, for $k \le k' \le d$. Note that the above definition is generic and subsumes the definition of $k$-fair ranking of~\cite{chakraborty2022, ijcai2025p38, chakraborty2026fairness}: given parameters $\alpha_i,\beta_i \in [0,1]$ for each group $G_i$, setting $\ell_i = \lfloor \alpha_i \cdot k \rfloor$ and $u_i = \lceil \beta_i \cdot k \rceil$ exactly recovers their definition.

Most practical applications demand constantly many designated prefixes to satisfy upper and lower bound constraints, and that motivates us to study the following stronger notion of $b$-strict fairness.
\begin{definition}[$b$-Strict Fair Ranking]
\label{def:strict-fair}
    Consider a partitioning of the candidate set $[d]$ into $g$ disjoint groups $G_1,\cdots, G_g$. Consider $b$ non-negative integers $1 \le k_1 \le k_2 \le \cdots \le k_b \le d$, and let $\bm{k}=\left(k_1,\cdots,k_b\right)$. For each group $G_i$, $i \in [g]$, and each $j \in [b]$, let $\ell_{i,j},u_{i,j}\in \mathbb{N}$ be the corresponding lower and upper bound parameters. For every $j\in[b]$, let $\bm{\ell}_j = (\ell_{1,j}, \ldots, \ell_{g,j})$, $\bm{u}_j = (u_{1,j}, \ldots, u_{g,j})$, and $\bm{\ell} =\left(\bm{\ell}_1,\cdots, \bm{\ell}_b\right)$, $\bm{u} =\left(\bm{u}_1,\cdots, \bm{u}_b\right)$. A ranking $\pi \in S_d$ is called \emph{$(\bm{\ell},\bm{u},\bm{k})$-$b$-strict fair} if it is $(\bm{\ell}_j,\bm{u}_j)$-top-$k_j$-fair for every $j \in [b]$.
\end{definition}

In general, the above definition subsumes the definition of strict fairness in~\cite{chakraborty2022} by setting $k_1=k$ and $b=d-k+1$, i.e., all prefixes of length at least $k$. Further, it also subsumes the notion of \emph{block fairness} of~\cite{chakraborty2022}: setting $k_1 = k, k_2 = 2k, \ldots, k_b = d$, $\ell_{i,j} = \lfloor \alpha_i \cdot j \cdot k \rfloor$, and $u_{i,j} = \lceil \beta_i \cdot j \cdot k \rceil$ exactly recovers the notion of block fairness. Finally, top-$k$ fairness is a special case of $b$-strict fairness where $b=1$ and $k_1=k$.

\noindent \textbf{Distance metrics. }For Spearman footrule, we use a generalized variant for two top-lists as in prior works~\cite{fagin2003comparing, chakraborty2026fairness}. To define that, for any top-$k$ list/ranking $\pi$, if $a \in D_{\pi}$, then let $\pi(a)$ denote the rank of candidate $a$ in $\pi$, otherwise, set $\pi(a) = k+1$. Then, the \emph{generalized Spearman footrule} distance between two top-lists $\pi, \sigma$ is defined as $F(\pi, \sigma) := \sum_{a \in D_\pi\cup D_\sigma} |\pi(a) - \sigma(a)|$. 

For Kendall-tau, we again use a generalized variant for two top-lists as in prior works~\cite{ailon2010aggregation, mathieu2020aggregate}. To define that, for any top list $\pi$, if $a \in D_{\pi}$, then let $\pi(a)$ denote the rank of candidate $a$ in $\pi$, otherwise, set $\pi(a) =+\infty$. Then, the \emph{generalized Kendall-tau} distance between two top-lists $\pi,\sigma$ is defined as $KT(\pi, \sigma) := \sum_{a,b\in [d]}\mathds{1}_{\pi(a) > \pi(b)}\cdot\mathds{1}_{\sigma(a) < \sigma(b)}$. 

When both $\pi$ and $\sigma$ are full rankings, these definitions coincide exactly with the standard notions of the Spearman footrule and Kendall-tau distance.

\noindent \textbf{Fair rank aggregation.} Let us now formally define the \emph{fair top-list aggregation} problem under the Spearman footrule distance; the corresponding problem under the Kendall-tau distance is defined analogously.

\begin{definition}[Fair Top-List Aggregation]
    \label{def:fair-top-list-aggregation}
    Consider a positive integer $b$. Given a set of top-lists $\pi_1,\cdots,\pi_n$ over a candidate set $[d]$ that are partitioned into $g$ disjoint groups $G_1,\cdots, G_g$, $\bm{k}=\left(k_1,\cdots,k_b\right)\in \mathbb{N}^b$, parameters $\bm{\ell} = \left( \ell_{1,1},\cdots,\ell_{g,b} \right)$ and $\bm{u} = \left( u_{1,1},\cdots,u_{g,b} \right)$, the \emph{fair top-list aggregation under $b$-strict fairness} seeks to find a $(\bm{\ell},\bm{u},\bm{k})$-$b$-strict fair ranking in $S_d$ that minimizes the objective function $\obj(\sigma) := \sum_{t=1}^n F(\pi_t,\sigma)$.
\end{definition}
In the above problem definition, each input $\pi_i$ may have different lengths; i.e., the corresponding subset $D_{\pi_i}$ (containing ranked candidates) may have different sizes. Further, when $b=1$ and $k_1=k$, the above definition formulates the \emph{fair top-list aggregation under top-$k$ fairness}. The above definition naturally extends to a more general weighted setting, where each input $\pi_t$ is associated with a weight $\lambda_t$, and the objective function is $\sum_{t=1}^n \lambda_t \cdot F(\pi_t,\sigma)$. We emphasize that all our results generalize to this weighted variant.

Let $\sigma^*$ be a fair ranking that minimizes $\obj(\sigma)$. Then we use $\opt$ to denote $\obj(\sigma^*)$. A fair ranking $\Tilde{\sigma}$ is called $\alpha$-approximate (for some $\alpha \ge 1$) aggregate fair ranking if $\obj(\Tilde{\sigma})\le \alpha \cdot \opt$.

%% file: sections/top-k-fair.tex
\section{Exact Algorithm for Fixed Number of Groups}
\label{sec:exact-aggregation-SF}
For ease of understanding, we first present our exact algorithm for top-list aggregation with top-$k$ fairness (Definition~\ref{def:fair-top-list-aggregation} with $b=1$ and $k_1=k$), proving~\autoref{thm:fair-top-k-SF}. We begin with the unweighted case, and then extend the algorithm to general weighted inputs. We also show how the same framework can be lifted to the general setting with $b$-strict fairness constraints.

\noindent \textbf{Reduction to a Fair Perfect Matching Problem. }
Given a set of top-lists $\pi_1,\cdots,\pi_n$, where let $|D_{\pi_t}| = k'_t \le d$.
Observe that the placement cost of assigning candidate $a$ to position $j$ is
\begin{equation}
    c_{a,j} := \sum_{t=1}^n |j-r_t(a)|
\label{eq:placement-cost}
\end{equation}
where $r_t(a) = \pi_t(a)$ if $a\in D_{\pi_t}$ and $r_t(a) = k'_t+1$ otherwise.
For unit weights, we can rewrite the objective function as $\operatorname{Obj}(\sigma)
=
\sum_{a\in [d]} c_{a,\sigma(a)}$. Observe that the problem is now reduced exactly to a \emph{minimum-cost perfect matching} problem between candidates and positions, with the additional constraint that the top-$k$ positions contain prescribed lower and upper numbers of candidates
from each group.

\noindent \textbf{Algebraic Encoding. }
Introduce variables $z,y_1,\ldots,y_g$ where $z$ tracks the objective value and $y_q$
tracks how many candidates from group $G_q$ are placed in the top-$k$
positions. For an edge $(a,j)$ between candidate $a$ and position $j$, define the
indicator
\begin{equation}
    \label{eq:indic-b}
    \gamma_q(a,j)
:= \mathds{1}\{a\in G_q,\ j\le k\},
\end{equation}
which has value one exactly when assigning candidate $a$ to position $j$ contributes one group-$q$ candidate to the top-$k$ prefix. Let $\xi_{a,j}$ be an edge variable. Define a $d\times d$
matrix $\mathcal M$ as follows
\[
\mathcal M_{a,j}
:=
\xi_{a,j}
z^{c_{a,j}}
\prod_{q=1}^g y_q^{\gamma_q(a,j)}
\]
and let $P(\boldsymbol{\xi};z,\mathbf y)
:= \det(\mathcal M)$ be the determinant of $\mathcal M$. Expanding this determinant gives
\[
P(\boldsymbol{\xi};z,\mathbf y)
=
\sum_{\sigma\in S_d}
\operatorname{sgn}(\sigma)
\left(
\prod_{a=1}^d \xi_{a,\sigma(a)}
\right)
z^{\operatorname{Obj}(\sigma)}
\prod_{q=1}^g y_q^{N_q^k(\sigma)}
\]
where $\operatorname{sgn}(\sigma) \in \{-1,+1\}$ is the parity of inversions for $\sigma$ and $N_q^k(\sigma) = \sum_{a\in[d]}\gamma_q(a,\sigma(a))$ is the number of candidates from group $G_q$ placed in the top-$k$ positions.
Observe that the presence of the monomial $z^C y_1^{m_1}\cdots y_g^{m_g}$ in $P(\boldsymbol{\xi};z,\mathbf y)$ encodes the existence of
a ranking with objective value $C$ and top-$k$ group-count vector
$\mathbf m = (m_1\cdots,m_g)$. However, rankings with the same objective value and group-count vector could cancel if we considered only the variables $z$ and $y_1, \ldots, y_g$. With the edge variables $\xi_{a,j}$, such
symbolic cancellations are avoided, since distinct rankings yield distinct
edge monomials $\prod_{a=1}^d \xi_{a,\sigma(a)}$. Thus, whenever such a ranking exists, the coefficient of $z^C y_1^{m_1}\cdots y_g^{m_g}$ is a nonzero polynomial in the edge variables. Randomly evaluating $\xi_{a,j}$ then allows us to detect the presence of the monomial $z^C y_1^{m_1}\cdots y_g^{m_g}$ with high probability using polynomial identity testing.

\noindent \textbf{Schwartz–Zippel Lemma}
Our algorithm relies on the following lemma~\cite{zippel1979probabilistic}, widely used in polynomial identity testing.
\begin{lemma}[Schwartz-Zippel Lemma]
\label{lem:SZ}
    Let $p(x_1, x_2, \dots, x_n)$ be a non-zero polynomial of total degree $d \ge 0$ over a field $\mathbb{F}$. Let $S$ be a finite subset of $\mathbb{F}$, and let $r_1, r_2, \dots, r_n$ be selected uniformly and independently at random from $S$. Then: $$\Pr[p(r_1, r_2, \dots, r_n) = 0] \le \frac{d}{|S|}.$$
\end{lemma}

\noindent \textbf{Coefficient Test. }
We next define the randomized subroutine used to test partial instances. Let $A$ be a candidate subset and $J$ a position subset with $|A|=|J|$. Given a target cost $C\in\mathbb Z_{\ge0}$ and a target group-count vector $\mathbf m=(m_1,\ldots,m_g)\in\mathbb Z_{\ge0}^g$, the subroutine \textsc{CoeffTest}$(A,J,C,\mathbf m,\delta')$ below decides whether there exists a bijection $\mu:A\to J$ such that $\sum_{a\in A} c_{a,\mu(a)}=C$ and $\sum_{a\in A} \gamma_q(a,\mu(a))=m_q$ for every $q\in[g]$ (with probability at least $1-\delta'$).

\begin{algorithm}[h]
\caption{\textsc{CoeffTest}$(A, J, C, \mathbf{m}, \delta')$}
\label{alg:coeff-test}
\begin{algorithmic}[1]
\STATE Choose a finite field $\mathbb F$ with $|\mathbb F|\ge d/\delta'$.
    \STATE For all $a\in A$ and $j\in J$, sample $\rho_{a,j}$ from $\mathbb F$ independently and uniformly at random.
    \STATE Construct the $|A|\times|J|$ matrix $\mathcal M$ with entries given by $\mathcal M_{a,j} = \rho_{a,j} z^{c_{a,j}}
    \prod_{q=1}^g y_q^{\gamma_q(a,j)}.$
    \STATE Compute $\det(\mathcal M)$ over the quotient ring $\mathbb F[z,y_1,\ldots,y_g]/ \langle z^{C+1}, y_1^{m_1+1}, \ldots, y_g^{m_g+1} \rangle$.
    \STATE If the coefficient of the monomial $z^C y_1^{m_1}\cdots y_g^{m_g}$ is nonzero then return \textsc{Yes}, otherwise return \textsc{No}.
\end{algorithmic}
\end{algorithm}

\begin{lemma}[Correctness of \textsc{CoeffTest}]
\label{lem:coeff-test}
The subroutine \textsc{CoeffTest} has one-sided error.  If it returns \textsc{Yes}, then a bijection with the target cost and target group-count vector exists. If such a bijection exists, then \textsc{CoeffTest} returns \textsc{Yes} with probability at least $1-\delta'$.
\end{lemma}

\begin{proof}
Consider the formal determinant before substituting random field elements. The coefficient of $z^C y_1^{m_1}\cdots y_g^{m_g}$ is given by $Q_{C,\mathbf m}(\boldsymbol{\xi}) = \sum_{\mu}
\operatorname{sgn}(\mu)
\prod_{a\in A}\xi_{a,\mu(a)}$ where the sum is over all bijections $\mu:A\to J$ satisfying $\sum_{a\in A}c_{a,\mu(a)}=C$ and $\sum_{a\in A}\gamma_q(a,\mu(a))=m_q$ for every $q\in[g]$. If no such bijection exists, then $Q_{C,\mathbf m}\equiv 0$, i.e., the polynomial $Q_{C,\mathbf m}$ is a zero polynomial, so the tested coefficient is always zero. Hence the algorithm never returns a false \textsc{Yes}.

Now suppose at least one such bijection exists.  Distinct bijections use distinct edge sets, and therefore give distinct monomials $\prod_{a\in A}\xi_{a,\mu(a)}$. Thus $Q_{C,\mathbf m}$ is a nonzero polynomial in the edge variables. Its total degree is exactly $|A|\le d$. By the Schwartz-Zippel lemma(\autoref{lem:SZ}), if the variables $\xi_{a,j}$ are evaluated independently and uniformly over a finite field $\mathbb F$, then $\Pr_{\boldsymbol{\rho}\sim \mathbb F^{|A|\times |J|}}\left[
Q_{C,\mathbf m}(\boldsymbol{\rho})=0
\right] \le \frac{d}{|\mathbb F|}$. With $|\mathbb F|\ge d/\delta'$, the
probability that the test outputs false-negative is at most $\delta'$.  Therefore \textsc{CoeffTest} returns
\textsc{Yes} with probability at least $1-\delta'$.
\end{proof}

\noindent \textbf{Overall Algorithm. }
Observe that for (unweighted) input top-lists, we have $0\le c_{a,j}\le nd$ for every candidate $a$ and position $j$. Hence every full ranking has objective value at most $C_{\max}:=nd^2$. Define the set of feasible group-count vectors \(\mathbf m =(m_1,\cdots,m_g)\),
\begin{equation}
    \label{eq:def-Q}
    \mathcal Q := \left\{\mathbf m\in\mathbb Z_{\ge0}^g:\forall q,~\ell_q\le m_q\le u_q,~\sum_{q=1}^g m_q=k \right\}.
\end{equation}
The algorithm tries every value $C\in\{0,1,\ldots,C_{\max}\}$ in increasing order and every group-count vector $\mathbf m\in\mathcal Q$. For each pair $(C,\mathbf m)$, it runs \textsc{CoeffTest} to decide whether there exists a ranking with objective value $C$ and group-count vector $\mathbf m$. If such a pair is found, the algorithm runs \textsc{ComputeFairRanking} on $(C,\mathbf m)$ to construct a corresponding fair ranking. This idea is implemented in \autoref{alg:exact-fair-toplist-footrule}.

Note that we use the following standard notation in the pseudocode of \textsc{ComputeFairRanking}: For any two vectors $\mathbf x = (x_1,\cdots,x_g), \mathbf y=(y_1,\cdots,y_g)$, we use $\mathbf x - \mathbf y$ to denote the vector obtained by doing coordinate-wise negation, i.e., $(x_1-y_1,\cdots,x_g-y_g)$; and we say $\mathbf x =(x_1,\cdots,x_g) \ge 0$ if for each $i \in [g]$, $x_i \ge 0$.

\begin{algorithm}[h]
\caption{\textsc{Exact-Fair-Ranking-Footrule}}
\label{alg:exact-fair-toplist-footrule}
\begin{algorithmic}[1]
\REQUIRE Top-lists $\pi_1,\cdots,\pi_n$ over $d$ candidates, groups $G_1,\ldots,G_g$,
prefix length $k$, parameters $(\ell_q,u_q)_{q=1}^g$, error parameter $\delta'$.
\STATE Compute $C_{\max}\gets nd^2$, $N_{\mathrm{calls}}\gets (C_{\max}+1)|\mathcal Q|+d^2$ (where $\mathcal Q$ is defined in~\eqref{eq:def-Q}), and $\delta'\gets\delta/N_{\mathrm{calls}}$.
\STATE Compute the placement cost $c_{a,j}$ for every $a\in[d]$ and $j\in[d]$ using~\eqref{eq:placement-cost}.
\FOR{each $C=0,1,\ldots,C_{\max}$ and $\mathbf m\in\mathcal Q$}
    \IF{\textsc{CoeffTest}$([d],[d],C,\mathbf m,\delta')=\textsc{Yes}$}
        \RETURN \textsc{ComputeFairRanking}$(C,\mathbf m,\delta')$.
    \ENDIF
\ENDFOR
\STATE \textbf{return} \textsc{Infeasible}.
\end{algorithmic}
\end{algorithm}

\begin{algorithm}[h]
\caption{\textsc{ComputeFairRanking}$(C^\star, \mathbf m^\star, \delta')$}
\label{alg:self-reduce}
\begin{algorithmic}[1]
\STATE $A\gets[d]$, $J\gets[d]$, $M\gets\varnothing$, $C\gets C^\star$, $\mathbf m\gets\mathbf m^\star$.
\WHILE{$A\ne\varnothing$}
    \STATE Select any candidate $a\in A$.
    \FOR{$j\in J$}
        \STATE Let $\bm{\gamma}(a,j)\gets(\gamma_1(a,j),\ldots,\gamma_g(a,j))$ (as in~\eqref{eq:indic-b}).
        \IF{$C-c_{a,j}\ge 0$ and $\mathbf m-\bm{\gamma}(a,j)\ge \mathbf 0$}
            \STATE $A'\gets A\setminus\{a\}$ and $J'\gets J\setminus\{j\}$.
            \STATE $C'\gets C-c_{a,j}$ and $\mathbf m'\gets \mathbf m-\bm{\gamma}(a,j)$.
            \IF{\textsc{CoeffTest}$(A', J', C', \mathbf m', \delta')=\textsc{Yes}$}
                \STATE $M\gets M\cup\{(a,j)\}$.
                \STATE $A\gets A'$, $J\gets J'$, $C\gets C'$, $\mathbf m\gets \mathbf m'$.
                \STATE \textbf{break}.
            \ENDIF
        \ENDIF
    \ENDFOR
    \IF{candidate $a$ is not placed in the for-loop}
        \RETURN \textsc{Fail}.
    \ENDIF
\ENDWHILE
\RETURN the ranking $\widehat\sigma$ induced by $M$, i.e.,
$\widehat\sigma(a)=j$ whenever $(a,j)\in M$.
\end{algorithmic}
\end{algorithm}

\begin{theorem}[Formalization of~\autoref{thm:fair-top-k-SF}]
\label{thm:constant-g-exact}
For every fixed number of groups $g$ and every failure probability $\delta>0$, \autoref{alg:exact-fair-toplist-footrule} runs in time $\mathrm{poly}(n, d, \log(1/\delta))$ and, with probability at least $1-\delta$, returns an optimal fair aggregate full ranking under the generalized Spearman footrule distance.
\end{theorem}

\begin{proof}
The algorithm scans objective values in increasing order and tests all vectors $\mathbf m\in\mathcal Q$. By \autoref{lem:coeff-test}, \textsc{CoeffTest} has no false positives. Hence the first pair $(C,\mathbf m)$ for which the algorithm receives \textsc{Yes} has objective value at least the optimum; except for one-sided false-negative events, this value is exactly the optimum.
The algorithm then calls \textsc{ComputeFairRanking} on this pair. This subroutine fixes one candidate-position pair at a time and uses \textsc{CoeffTest} to check whether the remaining instance still has a completion with the residual cost and residual group-count vector. Since \textsc{CoeffTest} has no false positives, every fixed edge preserves feasibility: conditioned on no false negative occurring during the self-reduction, the procedure returns a ranking with objective value $C$ and group-count vector $\mathbf m$. There are at most $N_{\mathrm{calls}}=(C_{\max}+1)|\mathcal Q|+d^2$ calls to \textsc{CoeffTest}: the first term accounts for the outer search over $(C,\mathbf m)$, and the second for the self-reduction in \textsc{ComputeFairRanking}. Since each call fails with probability at most $\delta'=\delta/N_{\mathrm{calls}}$, a union bound implies that the total failure probability is at most $\delta$. Therefore, the algorithm returns an optimal fair ranking with probability at least $1-\delta$.

It remains to bound the running time. For unweighted input top-lists, $C_{\max}=nd^2$. Moreover, $|\mathcal Q|\le(d+1)^g$, which is polynomial in $d$ for fixed $g$. Thus the number of coefficient tests is polynomial in $n$ and $d$. In each coefficient test, the determinant is computed over the quotient ring $\mathbb F[z,y_1,\ldots,y_g]/\langle z^{C+1},y_1^{m_1+1},\ldots,y_g^{m_g+1}\rangle$.
Each element of this ring has at most $(C+1)\prod_{q=1}^g(m_q+1)\le (C_{\max}+1)(d+1)^g$ coefficients, which is polynomial in $n$ and $d$ for fixed $g$. Since the quotient ring is commutative, a division-free determinant algorithm, such as the Berkowitz algorithm~\cite{berkowitz1984computing, rote2001division}, computes the determinant over this ring in time polynomial in $n$, $d$, and $\log(1/\delta)$. Hence, a naive implementation of our algorithm takes an overall running time polynomial in $n$, $d$, and $\log(1/\delta)$ for fixed $g$. %
This establishes the running time guarantee of~\autoref{thm:constant-g-exact}.
\end{proof}

\subsection{Extension to Weighted Inputs}
The result of \autoref{alg:exact-fair-toplist-footrule} can be generalized for weighted inputs as follows. Suppose each input top list $\pi_t$ is associated with a weight $\lambda_t$. Define $c_{a,j} := \sum_{t=1}^n \lambda_t |j-r_t(a)|$ and let $W:=\sum_{t=1}^n\lambda_t$. Then we have $0\le c_{a,j}\le Wd$, and so, one may take $C_{\max}:=Wd^2$. The running time is polynomial in $n, d$, and $W$ for any fixed $g$. Thus, for polynomially bounded weights $\lambda_t$, the algorithm remains polynomial (since there are polynomially many possible values for the optimum objective between $0$ and $C_{\max}$ and the algorithm only needs to enumerate over these possible values). %

%% file: sections/strict-fairness.tex
\subsection{Extension to $b$-Strict Fairness}
\label{sec:exact-aggregation-block-SF}

We now provide the details of the extension to $b$-strict fairness described in \autoref{sec:exact-aggregation-SF}. Throughout this subsection, both the number of groups $g$ and the number of constrained prefixes $b$ are fixed constants.

\noindent\textbf{Algebraic Encoding. } For every group $q\in[g]$ and prefix $r\in[b]$, introduce a variable $y_{q,r}$ that records the number of candidates from group $G_q$ placed in the top-$k_r$ positions. For a candidate-position pair $(a,j)$, define $$\gamma_{q,r}(a,j):=\mathds{1}\{a\in G_q,\ j\le k_r\}.$$ 
As before, let $z$ record the objective value and let $\xi_{a,j}$ be a formal edge variable. Define the $d\times d$ matrix $\mathcal M$ by
$$\mathcal M_{a,j}:=\xi_{a,j}z^{c_{a,j}}\prod_{q=1}^g\prod_{r=1}^b y_{q,r}^{\gamma_{q,r}(a,j)}.$$
Let $P(\boldsymbol{\xi};z,\mathbf y):=\det(\mathcal M)$. Expanding the determinant gives
\begin{align*}
    &P(\boldsymbol{\xi};z,\mathbf y)=\\
    &\qquad\sum_{\sigma\in S_d}\operatorname{sgn}(\sigma)\left(\prod_{a=1}^d\xi_{a,\sigma(a)}\right)z^{\operatorname{Obj}(\sigma)}\prod_{q=1}^g\prod_{r=1}^b y_{q,r}^{N_q^{k_r}(\sigma)},
\end{align*}
where $N_q^{k_r}(\sigma):=|\{a\in G_q:\sigma(a)\le k_r\}|$. Hence, for an objective value $C$ and a count table $\mathbf m=(m_{q,r})_{q\in[g],r\in[b]}$, the coefficient of $z^C\prod_{q=1}^g\prod_{r=1}^b y_{q,r}^{m_{q,r}}$ encodes rankings with objective value $C$ and prefix-count table $\mathbf m$. As in the top-$k$ case, distinct rankings yield distinct edge monomials, so the edge variables prevent symbolic cancellation.

\noindent\textbf{Feasible Count Tables. } Let $\mathcal N$ denote the set of count tables $\mathbf m=(m_{q,r})_{q\in[g],r\in[b]}$ satisfying
$$\ell_{q,r}\le m_{q,r}\le u_{q,r}\qquad\forall q\in[g],\ r\in[b],$$
$$0\le m_{q,1}\le m_{q,2}\le\cdots\le m_{q,b}\le |G_q|\qquad\forall q\in[g],$$
and
$$\sum_{q=1}^g m_{q,r}=k_r\qquad\forall r\in[b].$$
The monotonicity constraints are necessary because the number of candidates from a group cannot decrease as the prefix grows. Since each entry of a count table belongs to $\{0,\ldots,d\}$, we have $|\mathcal N|\le(d+1)^{gb}$, which is polynomial in $d$ for fixed $g$ and $b$.

\noindent\textbf{Coefficient Test. } Let $A$ be a candidate set and $J$ a position set with $|A|=|J|$. Given a target cost $C$ and a target count table $\mathbf m$, the subroutine \textsc{StrictCoeffTest} in \autoref{alg:strict-coeff-test} decides whether there exists a bijection $\mu:A\to J$ satisfying $\sum_{a\in A}c_{a,\mu(a)}=C$ and $\sum_{a\in A}\gamma_{q,r}(a,\mu(a))=m_{q,r}$ for every $q\in[g]$ and $r\in[b]$.

\begin{algorithm}[h]
\caption{\textsc{StrictCoeffTest}$(A,J,C,\mathbf m,\delta')$}
\label{alg:strict-coeff-test}
\begin{algorithmic}[1]
\STATE Choose a finite field $\mathbb F$ with $|\mathbb F|\ge d/\delta'$.
    \STATE Sample $\rho_{a,j}\in\mathbb F$ independently and uniformly for all $a\in A$ and $j\in J$.
    \STATE Construct the $|A|\times|J|$ matrix $\mathcal M$ with entries $\mathcal M_{a,j}=\rho_{a,j}z^{c_{a,j}}\prod_{q=1}^g\prod_{r=1}^b y_{q,r}^{\gamma_{q,r}(a,j)}$.
    \STATE Compute $\det(\mathcal M)$ over the quotient ring $\mathbb F[z,\{y_{q,r}\}_{q,r}]/\langle z^{C+1},\{y_{q,r}^{m_{q,r}+1}\}_{q,r}\rangle$.
    \STATE If the coefficient of $z^C\prod_{q=1}^g\prod_{r=1}^b y_{q,r}^{m_{q,r}}$ is nonzero then return \textsc{Yes}, otherwise return \textsc{No}.
\end{algorithmic}
\end{algorithm}

\begin{lemma}[Correctness of \textsc{StrictCoeffTest}]
\label{lem:strict-coeff-test}
The subroutine \textsc{StrictCoeffTest} has one-sided error. If it returns \textsc{Yes}, then a bijection with the target cost and target count table exists. If such a bijection exists, then \textsc{StrictCoeffTest} returns \textsc{Yes} with probability at least $1-\delta'$.
\end{lemma}

\begin{proof}
Before substituting random field elements, let $Q_{C,\mathbf m}(\boldsymbol{\xi})$ denote the coefficient of $z^C\prod_{q=1}^g\prod_{r=1}^b y_{q,r}^{m_{q,r}}$. This coefficient is the signed sum of the edge monomials $\prod_{a\in A}\xi_{a,\mu(a)}$ over all bijections $\mu:A\to J$ satisfying $\sum_{a\in A}c_{a,\mu(a)}=C$ and $\sum_{a\in A}\gamma_{q,r}(a,\mu(a))=m_{q,r}$ for every $q\in[g]$ and $r\in[b]$.

If no such bijection exists, then $Q_{C,\mathbf m}\equiv0$, so the tested coefficient is always zero, and the algorithm never returns a false \textsc{Yes}. Otherwise, distinct feasible bijections yield distinct edge monomials, and hence $Q_{C,\mathbf m}$ is a nonzero polynomial of degree $|A|\le d$. By the Schwartz--Zippel lemma (\autoref{lem:SZ}), one random evaluation over $\mathbb F$ evaluates this polynomial to zero with probability at most $d/|\mathbb F|$. With $|\mathbb F|\ge d/\delta'$, the probability that the random evaluation is zero is at most $\delta'$.
\end{proof}

\noindent\textbf{Overall Algorithm. }For unweighted input top-lists, $0\le c_{a,j}\le nd$, and therefore every full ranking has objective value at most $C_{\max}:=nd^2$. The algorithm scans objective values $C\in\{0,\ldots,C_{\max}\}$ in increasing order and count tables $\mathbf m\in\mathcal N$. Once \textsc{StrictCoeffTest} accepts a pair $(C,\mathbf m)$, the ranking is recovered using the same self-reduction as in \textsc{ComputeFairRanking}. The only modification is that the residual target is now a count table: after fixing an edge $(a,j)$, the algorithm subtracts $\gamma_{q,r}(a,j)$ from the residual count $m_{q,r}$ for every $q\in[g]$ and $r\in[b]$.

\begin{algorithm}[h]
\caption{\textsc{Exact-StrictFair-Ranking-Footrule}}
\label{alg:strict-fair-exact}
\begin{algorithmic}[1]
\REQUIRE Top-lists $\pi_1,\ldots,\pi_n$, groups $G_1,\ldots,G_g$, prefix lengths $k_1,\ldots,k_b$, quotas $(\ell_{q,r},u_{q,r})_{q\in[g],r\in[b]}$.
\STATE Compute $C_{\max}\gets nd^2$, $N_{\mathrm{calls}}\gets(C_{\max}+1)|\mathcal N|+d^2$, and $\delta'\gets\delta/N_{\mathrm{calls}}$.
\STATE Compute the placement costs $c_{a,j}$ for every $a,j\in[d]$ using \eqref{eq:placement-cost}.
\FOR{$C=0,1,\ldots,C_{\max}$ and $\mathbf m\in\mathcal N$}
    \IF{\textsc{StrictCoeffTest}$([d],[d],C,\mathbf m,\delta')=\textsc{Yes}$}
        \RETURN \textsc{ComputeFairRanking}$(C,\mathbf m,\delta')$.
    \ENDIF
\ENDFOR
\STATE \textbf{return} \textsc{Infeasible}.
\end{algorithmic}
\end{algorithm}

\begin{theorem}[Formalization of \autoref{thm:fair-strict-SF}]
\label{thm:strict-fair-exact-app}
For every fixed number of groups $g$, fixed number of constrained prefixes $b$, and failure probability $\delta>0$, \autoref{alg:strict-fair-exact} runs in time $\mathrm{poly}(n, d, \log(1/\delta))$ and, with probability at least $1-\delta$, returns an optimal full ranking satisfying the $b$-strict fairness constraints under the generalized Spearman footrule distance.
\end{theorem}

\begin{proof}
The correctness follows from the same argument as in \autoref{thm:constant-g-exact}. The algorithm scans objective values in increasing order, and \textsc{StrictCoeffTest} has no false positives. Hence, except for one-sided false-negative events, the first accepted pair has optimal objective value. The self-reduction preserves feasibility at every step and recovers a ranking realizing the accepted cost and count table. There are at most $(C_{\max}+1)|\mathcal N|+d^2$ coefficient-test calls, so setting $\delta'=\delta/N_{\mathrm{calls}}$ and applying a union bound gives total failure probability at most $\delta$.

For the running time, $C_{\max}=nd^2$ and $|\mathcal N|\le(d+1)^{gb}$, which are polynomial in $n$ and $d$ for fixed $g$ and $b$. In each coefficient test, the determinant is computed over a quotient ring whose elements have at most $(C+1)\prod_{q=1}^g\prod_{r=1}^b(m_{q,r}+1)\le(C_{\max}+1)(d+1)^{gb}$ coefficients. This is polynomial in $n$ and $d$ for fixed $g$ and $b$. Since the quotient ring is commutative, the determinant can be computed in polynomial time using a division-free determinant algorithm, such as the Berkowitz algorithm~\cite{berkowitz1984computing, rote2001division}, leading to the overall running time being polynomial in $n$, $d$, and $\log(1/\delta)$.
\end{proof}

%% file: sections/kendall-tau.tex
\subsection{Implications for Kendall-tau Distance}
\label{sec:fair-aggregation-KT}

We now discuss the extension of our results to obtain the following for fair top-list aggregation under the Kendall-tau distance. 

\begin{theorem}
\label{thm:exact-KT}
For every fixed number of groups $g$ and failure probability $\delta > 0$, there is a randomized algorithm that runs in time $\operatorname{poly}(n,d,\log(1/\delta))$ and, with probability at least $1-\delta$, returns a $2$-approximate fair full ranking under the generalized Kendall-tau distance.
\end{theorem}

For any two full rankings $\sigma$ and $\pi$, the Diaconis--Graham inequality~\cite{diaconis1977spearman} states that $KT(\sigma,\pi)\le F(\sigma,\pi)\le 2KT(\sigma,\pi)$. However, the upper bound can fail for the generalized distance notions between top-lists considered in this paper. For example, let $d=3$ and the candidate set is ${a,b,c}$. Then consider a top-list $\pi=(a)$ and a full ranking $\sigma=(a,b,c)$. Since $\sigma$ is consistent with every strict comparison specified by $\pi$, we have $KT(\sigma,\pi)=0$. Under the generalized footrule convention, however, the unranked candidates $b$ and $c$ are both assigned rank $2$, and hence $F(\sigma,\pi)=|1-1|+|2-2|+|3-2|=1$. Therefore, the inequality $F(\sigma,\pi)\le 2KT(\sigma,\pi)$ in general may fail to hold.

To transfer our approximation results for the Spearman footrule to generalized Kendall-tau, we use an extension-based variant of the footrule distance as follows. Let $\pi$ be a top-list with ranked domain $D_\pi$, and let $\sigma$ be a full ranking. The $\sigma$-extension $\pi_\sigma$ places the candidates in $D_\pi$ first, in the order specified by $\pi$, and then places the candidates in $[d]\setminus D_\pi$ in their relative order under $\sigma$. We define the \textit{extension-based Spearman footrule} distance by $F^{\mathrm{ext}}(\sigma,\pi):=F(\sigma,\pi_\sigma)$, where the right-hand side is the standard Spearman footrule distance between two full rankings. Note that the same extension-based distance was also considered in~\cite{mathieu2020aggregate}.

For the objective functions, we denote $$\obj_{KT}(\sigma):=\sum_{t=1}^n \lambda_t \cdot KT(\sigma,\pi_t)$$ and $$\obj_{F^{\mathrm{ext}}}(\sigma):=\sum_{t=1}^n \lambda_t\cdot F^{\mathrm{ext}}(\sigma,\pi_t).$$

\begin{remark}
    Generalized Kendall-tau coincides with its extension-based counterpart. Indeed, the extension $\pi_\sigma$ preserves every strict comparison specified by $\pi$, while candidates unranked by $\pi$ are ordered according to $\sigma$ and therefore create no additional inversions. Hence $KT(\sigma,\pi)=KT(\sigma,\pi_\sigma)$.
\end{remark}

We first establish the relation between the extension-based Spearman footrule distance and the generalized Kendall-tau distance.
\begin{lemma}
\label{lem:pointwise-footrule-kendall}
For every full ranking $\sigma$ and every top-list $\pi$, $\operatorname{KT}(\sigma,\pi)\le F^{\mathrm{ext}}(\sigma,\pi)\le 2\operatorname{KT}(\sigma,\pi)$.
\end{lemma}

\begin{proof}
By definitions, we have $\operatorname{KT}(\sigma,\pi)=\operatorname{KT}(\sigma,\pi_\sigma)$ and $F^{\mathrm{ext}}(\sigma,\pi)=F(\sigma,\pi_\sigma)$. Since both $\sigma$ and $\pi_\sigma$ are full rankings over the same candidate set, the Diaconis--Graham inequality gives $\operatorname{KT}(\sigma,\pi_\sigma)\le F(\sigma,\pi_\sigma)\le 2\operatorname{KT}(\sigma,\pi_\sigma)$. Substituting the above identities proves the claim.
\end{proof}

\begin{corollary}
\label{cor:profile-pointwise}
For every full ranking $\sigma$, it holds that 
$$\obj_{KT}(\sigma)\le \obj_{F^{\mathrm{ext}}}(\sigma)\le 2\obj_{KT}(\sigma).$$
\end{corollary}

Let $\mathcal F_b\subseteq S_d$ be the set of full rankings satisfying $b$-strict fairness constraint. Let  $\sigma_F^\star\in\arg\min_{\sigma\in\mathcal F_b}\obj_{F^{\mathrm{ext}}}(\sigma)$ be an optimal fair ranking under the extension-based Spearman footrule objective, and let $\sigma_{KT}^\star\in\arg\min_{\sigma\in\mathcal F_b}\obj_{KT}(\sigma)$ be an optimal fair ranking under the generalized Kendall-tau objective. Define $\opt_{KT}:=\obj_{KT}(\sigma_{KT}^\star)$.

\begin{lemma}
\label{lem:footrule-2-approx-kendall}
The ranking $\sigma_F^\star$ is a $2$-approximation for fair top-list aggregation under the generalized Kendall-tau distance; that is, $\obj_{KT}(\sigma_F^\star)\le 2\opt_{KT}$.
\end{lemma}

\begin{proof}
By \autoref{cor:profile-pointwise}, $\obj_{KT}(\sigma_F^\star)\le \obj_{F^{\mathrm{ext}}}(\sigma_F^\star)$. Since $\sigma_F^\star$ minimizes $\obj_{F^{\mathrm{ext}}}$ over the same feasible set $\mathcal F_b$, we have $\obj_{F^{\mathrm{ext}}}(\sigma_F^\star)\le \obj_{F^{\mathrm{ext}}}(\sigma_{KT}^\star)$. Again by \autoref{cor:profile-pointwise}, $\obj_{F^{\mathrm{ext}}}(\sigma_{KT}^\star)\le 2\obj_{KT}(\sigma_{KT}^\star)=2\opt_{KT}$. Combining these inequalities completes the proof.
\end{proof}

Finally, we show that the same algebraic framework can be used to compute an optimal fair top-list aggregation under the extension-based Spearman footrule distance. To this end, it suffices to show that this distance admits a position-separable decomposition. For the below lemma, we use the following notation: we use $(x)_+$ to denote $\max \{0,x\}$.
\begin{lemma}
\label{lem:extension-footrule-separable}
Let $\pi$ be a top-list with ranked domain $D_\pi$. Then, for every full ranking $\sigma$, we have 
$$F^{\mathrm{ext}}(\sigma,\pi)=2\sum_{a\in D_\pi}(\sigma(a)-\pi(a))_+.$$
\end{lemma}

\begin{proof}
Let $\pi_\sigma$ be the $\sigma$-extension of $\pi$. For every ranked candidate $a\in D_\pi$, we have $\pi_\sigma(a)=\pi(a)$. Define $P:=\sum_{a\in D_\pi}(\sigma(a)-\pi(a))_+$ and $N:=\sum_{a\in D_\pi}(\pi(a)-\sigma(a))_+$. Thus, the ranked candidates contribute $P+N$ to $F(\sigma,\pi_\sigma)$.

Since $\sigma$ and $\pi_\sigma$ are both full rankings, we have $$\sum_{a\in[d]}\sigma(a)-\pi_\sigma(a) = 0.$$
Therefore, $$\sum_{a\notin D_\pi}(\pi_\sigma(a)-\sigma(a))=-\sum_{a\in D_\pi}(\pi(a)-\sigma(a))=P-N.$$ Moreover, the extension preserves the relative order of the unranked candidates from $\sigma$, so each unranked candidate can only move downward. Hence, their total contribution to the footrule distance is exactly $P-N$. It follows that $F^{\mathrm{ext}}(\sigma,\pi)=F(\sigma,\pi_\sigma)=(P+N)+(P-N)=2P=2\sum_{a\in D_\pi}(\sigma(a)-\pi(a))_+$.
\end{proof}

By \autoref{lem:extension-footrule-separable}, the extension-based Spearman footrule objective is position-separable. In particular, for every full ranking $\sigma$, we also have $\obj_{F^{\mathrm{ext}}}(\sigma)=\sum_{a\in[d]}c^{\mathrm{ext}}_{a,\sigma(a)}$, where $c^{\mathrm{ext}}_{a,j}:=2\sum_{t:a\in D_{\pi_t}}\lambda_t\cdot(j-\pi_t(a))_+$. Therefore, the exact algorithm from \autoref{sec:exact-aggregation-SF} applies without any structural change: we replace the placement costs $c_{a,j}$ by $c^{\mathrm{ext}}_{a,j}$ in the determinant matrix, while keeping the fairness variables, coefficient test, outer search, and self-reduction unchanged. Consequently, for fixed $g$, the framework computes an optimal fair ranking under the extension-based Spearman footrule objective with the same success probability and asymptotic running time, proving~\autoref{thm:exact-KT}.

Finally, we apply the same algorithm detailed in the extension to $b$-Strict Fairness with the extension-based Spearman footrule distance, yielding the following result.

\begin{theorem}
\label{thm:b-strict-KT}
For every fixed number of groups $g$, fixed number of prefixes $b$, and failure probability $\delta > 0$, there is a randomized algorithm that runs in time $\operatorname{poly}(n,d,\log(1/\delta))$ and, with probability at least $1-\delta$, returns a $2$-approximate full ranking satisfying the $b$-strict fairness constraints under the generalized Kendall-tau distance.
\end{theorem}

%% file: sections/additive-approx.tex
\section{Additive Approximation for an Arbitrary Number of Groups}
\label{sec:additive-approx-SF}

In this section, we present a polynomial-time additive approximation algorithm for the general problem in which the number of groups is part of the input. More specifically, we prove~\autoref{thm:additive-approx}. For simplicity in exposition, we first present an algorithm for top-$k$ fairness, and then later extend to more general $b$-strict fairness.

\begin{theorem}
\label{thm:additive-fair-toplist-footrule}
For every $0 < \varepsilon \leq 1$, there is a polynomial-time algorithm that, given a top-list profile $\left(\pi_t,\lambda_t\right)_{t=1}^n$ over $d$ candidates partitioned into $g$ groups $G_1,\cdots,G_g$, parameters $\bm{\ell}, \bm{u}$ and a non-negative integer $k$, returns a $(\bm{\ell},\bm{u})$-top-$k$-fair (full) ranking $\widehat\sigma$ satisfying $\operatorname{Obj}(\widehat\sigma)\le \operatorname{OPT}+\varepsilon Wd^2$, where $W=\sum_{t=1}^n\lambda_t$ and is polynomially bounded.
\end{theorem}
Note that we present the above result directly for weighted instances; the result for the unweighted case follows as an immediate corollary by setting $\lambda_t=1$ and $W=n$. Further, our result extends to the case when we are asked to output a top-$k'$ (for some $k'\le d$) list instead of a full ranking.

\noindent \textbf{Coarse Position Blocks. }
Fix an accuracy parameter $\varepsilon>0$, and let $\Delta:=\lfloor \varepsilon d\rfloor$. If $\Delta=0$, we use singleton blocks and the algorithm below is exact. Otherwise, we partition the position set $[d]$ into consecutive intervals $I_1,\ldots, I_B$ such that each block has \emph{diameter} at most $\Delta$, i.e., $\max I_s-\min I_s\le \Delta$ for every $s\in[B]$, and the fairness boundary $k$ is a block boundary. Thus, the top-$k$ prefix is a union of whole blocks. Let $\mathcal B_{\mathrm{top}}:=\{s : I_s\subseteq\{1,\ldots,k\}\}$ be the set of blocks contained in the top-$k$ prefix.

The number of blocks $B=O(1/\varepsilon)$. Indeed, if $\Delta\ge1$, then $B\le 2\lceil d/(\Delta+1)\rceil+2$, where the extra factor accounts for refining the partition at the fairness boundary $k$ to ensure the fairness prefix boundary coincides with a block boundary. If $\Delta=0$, then $d<1/\varepsilon$, and hence $B=d=O(1/\varepsilon)$.

For every candidate $a$ and block $I_s$, define the \emph{coarse placement cost} by $\overline c_{a,s}:=\min_{j\in I_s} c_{a,j}$ (where $c_{a,j}$ is the same as in~\eqref{eq:placement-cost}). This is the cheapest cost of placing candidate $a$ somewhere inside block $I_s$.

\noindent \textbf{The Coarse Fair Block-Assignment Problem.}
We first solve a \emph{coarse assignment problem} in which candidates are assigned to position blocks rather than to individual positions. Let $y_{a,s}\in\{0,1\}$ indicate whether candidate $a$ is assigned to block $I_s$. Then the coarse problem is as follows:
\begin{align}
    \min \quad& \sum_{a\in[d]}\sum_{s\in[B]} \overline c_{a,s}y_{a,s}\label{prob:coarse_assignment}\\
    \text{s.t.} \quad& \sum_{s\in[B]} y_{a,s}=1\qquad \forall a\in[d]\nonumber\\
    & \sum_{a\in[d]}y_{a,s}=|I_s|\qquad \forall s\in[B]\nonumber\\
    & \ell_q\le \sum_{a\in G_q}\sum_{s\in\mathcal B_{\mathrm{top}}}y_{a,s}\le u_q\qquad \forall q\in[g].\nonumber
\end{align}
The first set of constraints assigns each candidate to exactly one block. The second ensures that each block receives exactly as many candidates as it has positions. The last set enforces the top-$k$ fairness constraints (recall notations from Definition~\ref{def:fair-ranking}, $\bm{\ell} = \left( \ell_1,\cdots,\ell_g \right)$, $\bm{u} = \left( u_1,\cdots,u_g \right)$). Since, by construction, the top-$k$ prefix is exactly the union of the blocks in $\mathcal B_{\mathrm{top}}$, these block-level constraints are equivalent to the desired fairness constraints after refinement.

\noindent \textbf{Dynamic Program for the Coarse Fair Block-Assignment Problem. }
We now show how to solve problem~\eqref{prob:coarse_assignment} exactly in time
$d^{O(B)}\operatorname{poly}(d,g)$ by dynamic programming. For each group $G_q$ and each count vector $\mathbf x=(x_1,\ldots,x_B)\in\mathbb Z_{\ge0}^B$ satisfying $\sum_{s=1}^B x_s=|G_q|$ and $\ell_q\le\sum_{s\in\mathcal B_{\mathrm{top}}}x_s\le u_q$, let $\phi_q(\mathbf x)$ be the minimum coarse cost of assigning exactly $x_s$ candidates of $G_q$ to block $I_s$ for every $s\in[B]$. Equivalently, $\phi_q(\mathbf x)$ is the optimum value of the following \emph{minimum-cost flow} problem 
\begin{align*}
    \min\quad &
    \sum_{a\in G_q}\sum_{s\in[B]} \overline c_{a,s}y_{a,s}\\
    \text{s.t.} \quad& \sum_{s\in[B]} y_{a,s}=1 \qquad \forall a\in G_q,\\
    & \sum_{a\in G_q}y_{a,s}=x_s \qquad \forall s\in[B].
\end{align*}
This problem can be solved in near-linear time for each fixed vector $\mathbf x$ using the algorithm of~\cite{chen2025maximum}.

We then combine the groups by dynamic programming. For $q=0,1,\ldots,g$ and a vector $\mathbf z=(z_1,\ldots,z_B)$ with $0\le z_s\le |I_s|$, let $\mathrm{DP}[q,\mathbf z]$ be the minimum coarse cost of assigning candidates from groups $G_1,\ldots,G_q$ so that exactly $z_s$ candidates have been assigned to block $I_s$ for every $s\in[B]$. Initialize $\mathrm{DP}[0,\mathbf 0]=0$ and all other states to $+\infty$. For $q=1,\ldots,g$, the transition is 
$$\mathrm{DP}[q,\mathbf z+\mathbf x]=\min\{\mathrm{DP}[q,\mathbf z+\mathbf x],\mathrm{DP}[q-1,\mathbf z]+\phi_q(\mathbf x)\},$$
where the min operation is over all feasible count vectors $\mathbf x$ for group $G_q$ and the update is applied only when $\mathbf z+\mathbf x\le (|I_1|,\ldots,|I_B|)$ coordinatewise. The optimum coarse cost is finally given by $\mathrm{DP}[g,(|I_1|,\ldots,|I_B|)]$.

We give the complete algorithm in \autoref{alg:additive-fair-toplist-footrule}.
\begin{algorithm}[h]
\caption{\textsc{Additive-Fair-TopList-Footrule}}
\label{alg:additive-fair-toplist-footrule}
\begin{algorithmic}[1]
\REQUIRE Top-rank profile $P=\left(\pi_t, \lambda_t\right)_{t=1}^n$, groups $G_1,\ldots,G_g$, fairness prefix $k$, quotas $(\ell_q,u_q)_{q=1}^g$, accuracy parameter $\varepsilon>0$.
\STATE Compute placement costs $c_{a,j}$ for all $a,j\in[d]$ using~\eqref{eq:placement-cost}.
\STATE Partition $[d]$ into consecutive blocks $I_1,\ldots,I_B$ of diameter at most $\Delta=\lfloor \varepsilon d\rfloor$, ensuring $k$ a block boundary.
\STATE Compute $\overline c_{a,s}:=\min_{j\in I_s}c_{a,j}$ for every candidate $a \in [d]$ and block $I_s$ for each $s \in [B]$.
\STATE Solve the coarse fair block-assignment problem exactly by dynamic programming.
\STATE Refine the position of candidates within each block by solving minimum-cost perfect matching with the original costs $c_{a,j}$.
\RETURN the full ranking $\widehat\sigma$ induced by the block-wise matchings.
\end{algorithmic}
\end{algorithm}

\noindent \textbf{Refinement Inside Blocks. }
Let $\widehat y$ be an optimal solution (obtained from above DP) to the coarse fair block-assignment problem~\eqref{prob:coarse_assignment}. For each block $I_s$, let 
\(
    A_s:=\{a\in[d]:\widehat y_{a,s}=1\}
\)
be the set of candidates assigned to $I_s$. By the block-capacity constraints, we have $|A_s|=|I_s|$. The algorithm now refines each block independently. For every block $I_s$, it computes a \emph{minimum-cost perfect matching} between the candidates $A_s$ and the positions in $I_s$ using the original placement costs $c_{a,j}$. That is, it finds a bijection $\mu_s:A_s\to I_s$ minimizing $\sum_{a\in A_s}c_{a,\mu_s(a)}$. Concatenating these block-wise matchings gives a full ranking $\widehat\sigma$. This refinement preserves fairness. Indeed, no candidate moves across a block boundary, and the top-$k$ prefix is a union of whole blocks. Therefore, the number of candidates from each group in the top-$k$ prefix is exactly the same after refinement as it was in the coarse assignment.

Our analysis uses the following arguments: An optimal fair aggregate ranking induces a feasible coarse block assignment whose rounded cost is at most $\operatorname{OPT}$; hence, the algorithm's optimal coarse assignment also has cost at most $\operatorname{OPT}$. Refining within blocks increases each candidate's cost by at most $W\Delta$, so the total additional cost is at most $W\Delta d\le \varepsilon Wd^2$, while fairness is preserved because the top-$k$ boundary coincides with a block boundary.

\begin{lemma}[Additive approximation under top-$k$ fairness]
\label{lem:additive-fair-toplist-footrule}
\autoref{alg:additive-fair-toplist-footrule} runs in time $d^{O(1/\varepsilon)}\operatorname{poly}(d,n,g)$ and returns a fair full ranking $\widehat\sigma$ satisfying $\operatorname{Obj}(\widehat\sigma)\le \operatorname{OPT}+\varepsilon Wd^2$, where $W:=\sum_{t=1}^n\lambda_t$. For unweighted inputs, this implies $\operatorname{Obj}(\widehat\sigma)\le \operatorname{OPT}+\varepsilon nd^2$.
\end{lemma}

\begin{proof}
Let $\sigma^\star$ be an optimal fair ranking and let $\operatorname{OPT} = \operatorname{Obj}(\sigma^\star)$. Let $y^\star$ be the block assignment induced by $\sigma^\star$, namely $y^\star_{a,s}=1$ if and only if $\sigma^\star(a)\in I_s$. Since $k$ is a block boundary and $\sigma^\star$ is fair, $y^\star$ is feasible for the coarse fair block-assignment problem. Moreover, by definition of $\overline c_{a,s}$, we have $\overline c_{a,s}\le c_{a,j}$ for every $j\in I_s$. Therefore the coarse cost of $y^\star$ is at most the true cost of $\sigma^\star$: $$\sum_{a,s}\overline c_{a,s}y^\star_{a,s}\le \sum_{a\in[d]}c_{a,\sigma^\star(a)}=\operatorname{OPT}.$$ 
Since $\widehat y$ is an optimal coarse assignment, it follows that $\sum_{a,s}\overline c_{a,s}\widehat y_{a,s}\le \operatorname{OPT}$.

Now fix a block $I_s$ and a candidate $a\in A_s$. Let us consider a position $j_a^\star\in\arg\min_{j\in I_s}c_{a,j}$, so $\overline c_{a,s}=c_{a,j_a^\star}$. 
Observe that for any $j_1, j_2$,
\begin{align*}
    |c_{a,j_1} - c_{a,j_2}| &= \sum_{t=1}^n\lambda_t\big||j_1 - r_t(a)| - |j_2 - r_t(a)|\big|\\
    &\leq \sum_{t=1}^n\lambda_t|j_1 - j_2|\\
    &= W|j_1 - j_2|,
\end{align*}
thus, the placement cost function $c_{a,j}$ is $W$-Lipschitz in $j$. Combining with the fact that $I_s$ has diameter at most $\Delta$, we have, for every $j\in I_s$,
$$c_{a,j}\le c_{a,j_a^\star}+W|j-j_a^\star|\le \overline c_{a,s}+W\Delta.$$ 

Recall,
\begin{equation}
    \label{eq:As}
    A_s:=\{a\in[d]:\widehat y_{a,s}=1\}
\end{equation}

Thus any assignment of the candidates $A_s$ to positions in $I_s$ has total cost at most $\sum_{a\in A_s}\overline c_{a,s}+W\Delta |A_s|$. The algorithm chooses the minimum-cost such assignment, so this bound applies to the refinement it returns. Summing over all blocks gives 
\begin{align*}
    \operatorname{Obj}(\widehat\sigma)&\le \sum_{s\in[B]}\sum_{a\in A_s}\overline c_{a,s}+W\Delta\sum_{s\in[B]}|A_b|\\
    &=\sum_{a,s}\overline c_{a,s}\widehat y_{a,s}+W\Delta d\\
    &\le \operatorname{OPT}+\varepsilon Wd^2.
\end{align*} 
Finally, the refinement preserves the block assignment and $k$ is a block boundary, so the returned ranking is fair.

To bound the running time, observe that the number of blocks is $B=O(1/\varepsilon)$. For each group $G_q$, the number of possible block-count vectors $\mathbf x\in\mathbb Z_{\ge0}^B$ with $\sum_{s=1}^B x_s=|G_q|$ is at most $(|G_q|+1)^B\le(d+1)^B$. For each such vector, $\phi_q(\mathbf x)$ is computed by any standard polynomial-time min-cost flow computation (one may even use a near-linear-time algorithm of~\cite{chen2025maximum}). The global dynamic program has at most $\prod_{s=1}^B(|I_s|+1)\le(d+1)^B=d^{O(1/\varepsilon)}$ states, and each transition considers at most $(d+1)^B$ vectors for the current group. Hence the coarse assignment step takes time $d^{O(B)}\operatorname{poly}(d,g)=d^{O(1/\varepsilon)}\operatorname{poly}(d,g)$. The final block refinements are minimum-cost bipartite matchings, one per block, and hence take polynomial time. Computing all placement costs takes polynomial time in $n$ and $d$. Therefore the total running time is $d^{O(1/\varepsilon)}\operatorname{poly}(d,n,g)$.
\end{proof}

\subsection{Extension to $b$-Strict Fairness}
We now provide the details of the extension to $b$-strict fairness. Throughout this subsection, both $\varepsilon>0$ and $b$ are fixed constants, while the number of groups $g$ may be part of the input.

\noindent\textbf{Coarse Position Blocks. } Let $\Delta:=\lfloor\varepsilon d\rfloor$. As in the top-$k$ case, we partition $[d]$ into consecutive intervals $I_1,\ldots,I_B$ of diameter at most $\Delta$. We additionally require every constrained prefix boundary $k_1,\ldots,k_b$ to be a block boundary. Hence, for every $r\in[b]$, the prefix $\{1,\ldots,k_r\}$ is a union of whole blocks. Since introducing each boundary increases the number of blocks by at most one, we have $B=O(b+1/\varepsilon)$. For every candidate $a$ and block $I_s$, define the coarse placement cost by $\overline c_{a,s}:=\min_{j\in I_s}c_{a,j}$.

\noindent\textbf{Coarse Assignment Problem. }Let $y_{a,s}\in\{0,1\}$ indicate whether candidate $a$ is assigned to block $I_s$. For every prefix boundary $k_r$, define $\mathcal B_r:=\{s\in[B]:I_s\subseteq\{1,\ldots,k_r\}\}$. The coarse assignment problem minimizes $\sum_{a\in[d]}\sum_{s\in[B]}\overline c_{a,s}y_{a,s}$ subject to $\sum_{s\in[B]}y_{a,s}=1$ for every $a\in[d]$, $\sum_{a\in[d]}y_{a,s}=|I_s|$ for every $s\in[B]$, and $\ell_{q,r}\le\sum_{a\in G_q}\sum_{s\in\mathcal B_r}y_{a,s}\le u_{q,r}$ for every $q\in[g]$ and $r\in[b]$. Since each $k_r$ is a block boundary, these constraints exactly enforce the required group counts in every constrained prefix.

\noindent\textbf{Dynamic Program. }The same dynamic program used for top-$k$ fairness applies. For every group $G_q$ and vector $\mathbf x=(x_1,\ldots,x_B)\in\mathbb Z_{\ge0}^B$, let $\phi_q(\mathbf x)$ be the minimum coarse cost of assigning exactly $x_s$ candidates of $G_q$ to block $I_s$ for every $s\in[B]$. A vector $\mathbf x$ is feasible for group $G_q$ if $\sum_{s=1}^B x_s=|G_q|$ and $\ell_{q,r}\le\sum_{s\in\mathcal B_r}x_s\le u_{q,r}$ for every $r\in[b]$. For each feasible vector, $\phi_q(\mathbf x)$ can be computed by a minimum-cost flow algorithm. The group-wise configurations are then combined by the same dynamic program over cumulative block occupancies. Since $B=O(b+1/\varepsilon)$, the number of states and the number of feasible vectors considered for each group are both bounded by $d^{O(b+1/\varepsilon)}$. Hence the coarse problem can be solved in time $d^{O(b+1/\varepsilon)}\operatorname{poly}(d,n,g)$.

\noindent\textbf{Refinement. }Let $\widehat y$ be an optimal coarse assignment, and let $A_s:=\{a\in[d]:\widehat y_{a,s}=1\}$ be the candidates assigned to block $I_s$. For every block $I_s$, we compute a minimum-cost perfect matching between $A_s$ and the positions in $I_s$ using the original placement costs $c_{a,j}$. Concatenating these block-wise matchings gives a full ranking $\widehat\sigma$. Since the refinement does not move any candidate across a block boundary and every constrained prefix boundary $k_r$ is a block boundary, all $b$-strict fairness constraints are preserved. Let us refer to this extended version of Algorithm~\ref{alg:additive-fair-toplist-footrule} as \textsc{Extended-Additive-Fair-TopList-Footrule}.

\begin{theorem}[Formalization of \autoref{thm:additive-approx}]
\label{thm:additive-strict-fair-app}
For every fixed integer $b>0$ and every $\varepsilon>0$, the algorithm \textsc{Extended-Additive-Fair-TopList-Footrule}, given $n$ (weighted) top-lists $(\pi_t,\lambda_t)_{t=1}^n$ on $d$ candidates and $\bm{\ell},\bm{u},\bm{k}$, runs in time $d^{O(b+1/\varepsilon)}\operatorname{poly}(d,n,g)$ and returns a $(\bm{\ell},\bm{u},\bm{k})$-$b$-strict fair full ranking $\widehat\sigma$ satisfying $\operatorname{Obj}(\widehat\sigma)\le\operatorname{OPT}+\varepsilon Wd^2$, where $W=\sum_t \lambda_t$. For unweighted inputs, this implies $\operatorname{Obj}(\widehat\sigma)\le \operatorname{OPT}+\varepsilon nd^2$.
\end{theorem}

\begin{proof}
The proof follows the same argument as that of \autoref{lem:additive-fair-toplist-footrule}. In particular, let $\sigma^\star$ be an optimal $b$-strict fair ranking, and let $y^\star$ be the coarse assignment induced by $\sigma^\star$. Since every constrained prefix boundary $k_r$ is a block boundary, each prefix $\{1,\ldots,k_r\}$ is a union of whole blocks. Hence $y^\star$ satisfies all coarse assignment and fairness constraints. By the definition of the coarse costs, $\sum_{a,s}\overline c_{a,s}y^\star_{a,s}\le\sum_{a\in[d]}c_{a,\sigma^\star(a)}=\operatorname{OPT}$. Therefore, if $\widehat y$ is an optimal coarse assignment, then $\sum_{a,s}\overline c_{a,s}\widehat y_{a,s}\le\operatorname{OPT}$.

Now fix a candidate $a$ assigned to a block $I_s$. Since $c_{a,\cdot}$ is $W$-Lipschitz and the diameter of $I_s$ is at most $\Delta$, every position $j\in I_s$ satisfies $c_{a,j}\le\overline c_{a,s}+W\Delta$. Thus, the minimum-cost perfect matching used in the refinement has total cost at most $\sum_{a\in A_s}\overline c_{a,s}+W\Delta|A_s|$. Summing over all blocks gives $\operatorname{Obj}(\widehat\sigma)\le\sum_{a,s}\overline c_{a,s}\widehat y_{a,s}+W\Delta d\le\operatorname{OPT}+\varepsilon Wd^2$.

Finally, the refinement is performed only within coarse blocks, and every constrained prefix boundary is a block boundary. Therefore, the group counts in every constrained prefix remain unchanged, and $\widehat\sigma$ is $b$-strict fair. The running-time bound follows from $B=O(b+1/\varepsilon)$ and the same dynamic-programming analysis as in the top-$k$ case.
\end{proof}

%% file: sections/top-list-output.tex
\section{Extension to Top-List Outputs}
\label{app:extension-top-list-output}

In this section, we explain how our algorithms extend to the setting in
which the desired output is a top-$k'$ list, for any $k'\le d$.  We
assume that every prefix appearing in the fairness constraints has length
at most $k'$.  In particular, for top-$k$ fairness, we require $k\le k'$, and for $b$-strict fairness, $k_b \le k'$.

For two top lists $\tau$ and $\pi$, we use the \emph{generalized Spearman
footrule} (as in~\cite{fagin2003comparing})
\[
F(\tau,\pi)
=
\sum_{a\in D_\tau\cup D_\pi}
\left|\tau^\star(a)-\pi^\star(a)\right|,
\]
where
\[
\tau^\star(a)
=
\begin{cases}
\tau(a), & a\in D_\tau,\\
|D_\tau|+1, & a\notin D_\tau,
\end{cases}
\]
and $\pi^\star$ is defined analogously.  In particular, a candidate
absent from both lists contributes zero.

\paragraph{Extension of the exact algorithms for a fixed number of groups.}
Recall that our exact algorithm reduces fair aggregation to a weighted
bipartite perfect-matching instance.  We modify this reduction by
introducing $k'$ genuine output positions and $d-k'$ dummy positions.

For a candidate $a$ and a genuine position $j\le k'$, define
\[
c_{a,j}
:=
\sum_{t=1}^n
\begin{cases}
|j-\pi_t(a)|, & a\in D_t,\\
|j-(|D_t|+1)|, & a\notin D_t,
\end{cases}
\]
where $D_t$ is the domain of the input top list $\pi_t$.
This is precisely the contribution of candidate $a$ when it is ranked at
position $j$ in the output.

For every dummy position $j>k'$, define
\[
c_{a,j}
:=
c_{a,\bot}
:=
\sum_{t:\,a\in D_t}
|k'+1-\pi_t(a)|.
\]
Indeed, when $a$ is omitted from the output top-$k'$ list, its output
pseudo-rank is $k'+1$.  It contributes to the distance from $\pi_t$
exactly when $a\in D_t$; if $a$ is absent from both lists, it does not
belong to their domain union and contributes zero.

Thus all dummy positions have the same cost for a fixed candidate.
Every perfect matching assigns exactly $k'$ candidates to the genuine
positions and the remaining $d-k'$ candidates to dummy positions.  The
cost of the matching is exactly the total generalized Spearman footrule
cost of the induced output top-$k'$ list.  We output the candidates
matched to positions $1,\ldots,k'$ and discard the ordering of candidates
matched to dummy positions.

The resulting problem is again a fairness-constrained minimum-cost
perfect-matching instance.  Hence the algebraic algorithms of
Section~\ref{sec:exact-aggregation-SF} apply without further changes.
The same argument extends to $b$-strict fairness, provided all $b$
constrained prefixes have length at most $k'$.

\paragraph{Extension of the additive approximation algorithm.}
We next extend the additive approximation algorithm of
Section~\ref{sec:additive-approx-SF}.  Partition the genuine position set
$[k']$ into consecutive blocks of diameter at most
\[
\Delta:=\lfloor\varepsilon k'\rfloor,
\]
making every relevant fairness prefix a block boundary.  Add one final
dummy block
\[
I_{\bot}:=\{k'+1,\ldots,d\}
\]
of capacity $d-k'$.

For every genuine block $I_s$, define
\[
\overline c_{a,s}
:=
\min_{j\in I_s}c_{a,j}.
\]
For the dummy block, define
\[
\overline c_{a,\bot}
:=
c_{a,\bot}.
\]
Because every dummy position has the same candidate-dependent cost,
assigning a candidate to $I_{\bot}$ incurs exactly
$\overline c_{a,\bot}$, and no refinement or rounding loss arises from
this block.

We solve the coarse fair block-assignment problem exactly as before.
Afterward, for each genuine block, we compute a minimum-cost matching
between the candidates assigned to that block and its positions.  The
dummy block requires no refinement.

Only the $k'$ candidates assigned to genuine positions incur rounding
loss.  Since each placement-cost function is $W$-Lipschitz, where $W$
is the total input weight, the total additional cost is at most
\[
Wk'\Delta
\le
\varepsilon W(k')^2.
\]
Consequently, the algorithm returns a fair top-$k'$ list $\widehat\tau$
satisfying
\[
\operatorname{Obj}(\widehat\tau)
\le
\operatorname{OPT}
+
\varepsilon W(k')^2.
\]
The number of genuine blocks is $O(1/\varepsilon)$, and the addition of
the single dummy block does not change the asymptotic running time.

%% file: sections/appendix.tex
\section{Previous Work on Fair Top-List Aggregation}
\label{sec:prev}
In this section, we briefly explain how the framework of~\citet{chakraborty2022} for fair rank aggregation extends to fair aggregation from top-list inputs under the generalized Spearman footrule, although this extension was not stated explicitly in their work.

We first recall the generalized Spearman footrule distance. For a top list $\pi$ and a candidate $a\in[d]$, define
\[
\pi(a)
:=
\begin{cases}
\text{the rank of }a\text{ in }\pi, & a\in D_\pi,\\
|D_\pi|+1, & a\notin D_\pi.
\end{cases}
\]
Following~\citet{fagin2003comparing,chakraborty2026fairness}, the generalized Spearman footrule distance between two top lists $\pi$ and $\sigma$ is
\[
F(\pi,\sigma)
:=
\sum_{a\in D_\pi \cup D_\sigma} |\pi(a)-\sigma(a)|.
\]
This distance is a metric on top lists; see, for example, Proposition~3.8 of~\citet{fagin2003comparing}.

As observed at the beginning of Section~\ref{sec:exact-aggregation-SF}, unconstrained aggregation from top-list inputs under generalized Spearman footrule reduces in polynomial time to a minimum-cost perfect-matching problem. Consequently, an optimal aggregate ranking can be computed in polynomial time. Moreover, the methods of~\citet{celis2018ranking} can be used to compute, in polynomial time, a closest fair ranking under either top-$k$ fairness or $b$-strict fairness.

Using these two procedures as subroutines in the second meta-algorithm of~\citet{chakraborty2022}, specifically Algorithm~5, yields a polynomial-time $3$-approximation for fair top-list aggregation under generalized Spearman footrule. Indeed, the analyses of Theorem~4.8 and Lemma~4.9 in~\citet{chakraborty2022} apply without modification in this setting.

\paragraph{Why the same argument does not apply to generalized Kendall-tau and extension-based Spearman footrule. }
The preceding $3$-approximation argument relies crucially on the fact
that all input and output rankings lie in a common metric space.  In
particular, the analysis of Algorithm~5 in~\citet{chakraborty2022} uses
the triangle inequality twice.  The second application requires
\[
\rho(\pi^\star,\sigma^\star)
\le
\rho(\pi^\star,\pi)+\rho(\pi,\sigma^\star),
\]
where $\rho(\cdot,\cdot)$ is the underlying distance function, $\pi^\star$ is an unconstrained aggregate, $\sigma^\star$ is an
optimal fair aggregate, and $\pi$ is an input ranking.

For generalized Kendall-tau on top-list inputs, this inequality need
not hold.  Pairs tied or unranked in the intermediate top list $\pi$ are
ignored by the generalized distance, even though $\pi^\star$ and
$\sigma^\star$ may order those pairs differently.  For example, let
\[
\pi=(a),\qquad
\pi^\star=(a,b,c),\qquad
\sigma^\star=(a,c,b).
\]
Then
\[
KT(\pi^\star,\pi)=KT(\pi,\sigma^\star)=0,
\]
whereas
\[
KT(\pi^\star,\sigma^\star)=1.
\]
Hence the required triangle inequality fails.  Therefore, even though
unconstrained top-list aggregation under generalized Kendall-tau admits
a PTAS~\cite{mathieu2020aggregate}, substituting that PTAS into the
meta-algorithm \emph{does not} yield $3+\epsilon$ guarantee, since
the underlying analysis itself no longer applies.

A similar obstruction arises for the extension-based Spearman footrule.
There, the unranked portion of a top list is completed according to the
full ranking against which it is compared.  Consequently, the completion
of the intermediate top list $\pi$ is different in
$F^{\mathrm{ext}}(\pi^\star,\pi)$ and
$F^{\mathrm{ext}}(\pi,\sigma^\star)$.  Thus these quantities are not
distances induced by a single fixed representation of $\pi$, and the
triangle inequality required by the meta-algorithm cannot be invoked.
Accordingly, the $3$-approximation framework of~\citet{chakraborty2022}
does not extend to either generalized Kendall-tau or the
extension-based Spearman footrule on top-list inputs.  Our algebraic
approach avoids this issue by optimizing the relevant
candidate-position objective directly while enforcing the fairness
constraints within the same formulation.

\section{NP-Hardness for Arbitrary Number of Groups}
\label{app:hardness}

We show that fair rank aggregation under Spearman footrule distance is NP-hard once the number of groups is part of the input, and that hardness already holds in the simplest fairness regime, where constraints are imposed only on the top-$k$ prefix. Throughout this section, every input is a full ranking and every weight equals one, so the problem is a special case of Definition~\ref{def:fair-top-list-aggregation} with $b=1$, $k_1=k$, and $\lambda_t=1$.

Fix a multiset $\mathcal{P}$ of full rankings over $[d]$ with $|\mathcal{P}| = n$. For a full ranking $\sigma\in S_d$ the objective is $\obj(\sigma)=\sum_{\pi\in\mathcal{P}}F(\pi,\sigma)=\sum_{a\in[d]}c_{a,\sigma(a)}$, where $c_{a,j}=\sum_{\pi\in\mathcal{P}}|\pi(a)-j|$ is the placement cost given in \eqref{eq:placement-cost} specialized to full rankings. Let $\mathcal{F}_k\subseteq S_d$ denote the set of $(\bm{\ell},\bm{u})$-top-$k$-fair rankings. The decision problem is: given a threshold $\theta$, decide whether some $\sigma\in\mathcal{F}_k$ satisfies $\obj(\sigma)\le\theta$.

\begin{theorem}\label{thm:hardness}
Fair rank aggregation under the Spearman footrule distance is NP-hard when the number of groups is part of the input, even when fairness is imposed only on the top-$k$ prefix.
\end{theorem}

We provide a reduction from \emph{fair colorful weighted perfect matching}, which asks for a maximum-weight perfect matching of a bipartite graph subject to lower and upper bounds on how many left vertices of each color are matched into a distinguished set of right vertices; this problem is NP-hard when the number of colors is part of the input, and the hard instances may be taken with $0/1$ weights (Chakraborty et al.\ 2026c). The obstacle is that the Spearman Footrule distance places rigid geometric constraints on the achievable placement costs: an arbitrary cost matrix need not be realizable as $c_{a,j}$ for any $\mathcal{P}$. The next lemma removes this obstacle by showing that every integer cost matrix is realizable up to a fixed offset for each column and row, which is sufficient to achieve the reduction. We acknowledge that the idea behind the construction below was initially proposed by the LLM; however, the authors have verified it and formalized it for presentation in its current form, and thus take full responsibility.

\paragraph{Realizing arbitrary costs by footrule placements. }
\begin{lemma}
    \label{lem:realize}
    Let $A\in\mathbb{Z}^{d\times d}$ have polynomially bounded entries. One can construct in polynomial time a multiset $\mathcal{P}$ of full rankings over $[d]$ together with integers $\rho_1,\dots,\rho_d$ and $\gamma_1,\dots,\gamma_d$ such that the induced placement costs satisfy
    \[
    c_{a,j}=2d\,A_{a,j}+\rho_a+\gamma_j\qquad\text{for all }a,j\in[d].
    \]
    Consequently, for every $\sigma\in S_d$, $$\sum_{a \in [d]}c_{a,\sigma(a)}=2d\sum_{a\in [d]}A_{a,\sigma(a)}+\sum_{a\in [d]}\rho_a+\sum_{j\in [d]}\gamma_j,$$ so minimizing $\obj$ is equivalent to minimizing the assignment cost induced by $A$.
\end{lemma}

\begin{proof}
For any multiset of full rankings $\mathcal{P}$, define the $d \times d$ occupancy matrix $Q$ by setting its entries as 
$$Q_{a,r}:=|\{\pi\in\mathcal{P}:\pi(a)=r\}|.$$ 

Essentially, the entry $(a, r)$ in the matrix counts the number of rankings where the candidate $a$ is placed at position $r$. 

Given such an occupancy matrix corresponding to a set of full rankings, the actual cost of placing a candidate $a$ at a position $j$ can be obtained by applying a linear function 
\[
T(Q)_{a,j} := \sum_{r=1}^{d}Q_{a,r}\,|j-r|.
\]

Consider any row of $A$. Let us write the first difference as 
\[
\Delta A_{a,r}:=A_{a,r+1}-A_{a,r}
\]
and the second difference as 
\[
\Delta^2 A_{a,r}:=A_{a,r-1}-2A_{a,r}+A_{a,r+1}.
\]
Now construct a $d \times d$ matrix $Q^0$ as follows.
For any $a$, let
$$Q^0_{a,1} = d\,\Delta A_{a,1}-\sum_{a'=1}^{d}\Delta A_{a',1},$$
$$Q^0_{a,r} = d\,\Delta^2 A_{a,r}-\sum_{a'=1}^{d}\Delta^2 A_{a',r}\ \text{ for } 2\le r\le d-1,$$
and $$Q^0_{a,d} = -\sum_{r=1}^{d-1}Q^0_{a,r}.$$ 
By the choice of $Q^0_{a, d}$, it is clear that every row of $Q^0$ sums to zero. Further, one can verify that each of the first $d-1$ columns sums to zero. Given that, and the definition of each of the entries in the last column, the last column must then sum to zero as well. 

Next, let $H=1+\max_{a,r}|Q^0_{a,r}|$ and create a matrix $Q$ such that for all $a,j$,
\[
Q_{a,j} = Q^0_{a,j}+H.
\]
Then it is clear that $Q$ is nonnegative with all row and column sums equal to $n=Hd$.

Now let us compare $T(Q)$ with $2dA$. Computing $T(Q)_{a, j}$ for any $a, j$ is complex due to the summation terms in the transformation. Therefore, let us instead consider 
\[
T(Q)_{a,j-1}-2T(Q)_{a,j}+T(Q)_{a,j+1}.
\]
Fix any $a$. For $2 \le j \le d-1$, we have
\begin{align*}
    &T(Q)_{a,j-1}- 2T(Q)_{a,j}+T(Q)_{a,j+1} \\
    & = \sum_{r=1}^d (Q^0_{a, r} + H) (|j - 1 - r| - 2|j - r| + |j + 1 - r|) \\
    & = 2 Q_{a, j}^0 + 2H\\
    & = 2d\,\Delta^2 A_{a,j}-2\sum_{a'=1}^d\Delta^2 A_{a',j} + 2H \\
    & = 2d (A_{a, j-1} - 2A_{a, j} + A_{a, j+1}) - \eta_j
\end{align*}
where $\eta_j := 2\sum_{a'=1}^d\Delta^2 A_{a',j} + 2H$, which is independent of $a$.
The first step comes from that fact that $|j - 1 - r| - 2|j - r| + |j + 1 - r| = 2$ when $r = j$, and 0 otherwise, and the second from definition of $Q_{a, j}^0$. This shows that the second differences of $T(Q)_{a,j}$ and $2dA_{a,j}$ are the same, up to some value for each column that is dependent only on $j$.

Additionally, for $j = 1$, we have

\begin{align*}
     T(Q)_{a,2}&-T(Q)_{a,1} \\
    &= \sum_{r=1}^d (Q_{a, r}^0 + H) (|2 - r| - |1 - r|) \\
    &= - Q_{a, 1} + \sum_{r=2}^d Q_{a, r}^0 + H(d-2)  \\
    &= -2Q_{a, 1} + H(d-2)\\
    &= -2 (d \Delta_{a, 1} - \sum_{a'=1}^d \Delta A_{a',1}) + H(d-2)\\
    &= 2d (A_{a, 1} - A_{a, 2}) - \eta_1
\end{align*}
where $\eta_1 := 2\sum_{a'=1}^d \Delta A_{a',1} + H(d-2)$, which is a value independent of $a$. The first step comes from the fact that $|2 - r| + |1 - r| = -1$ when $r = 1$, and $1$ when $r \ge 2$, and the second step comes from the fact that as each row of $Q^0$ sums to 0, it must hold that $-Q_{a,1} = \sum_{r=2}^d Q_{a, r}$. 

Consider the difference matrix with entries $D_{a,j} =T(Q^0)_{a,j}-2dA_{a,j}$. Observe that for any $a$, it holds that $D_{a,2} - D_{a,1} = \eta_1$, and for $2 \le j \le d-1$, $D_{a,j-1} - 2D_{a,j} + D_{a, j+1} = \eta_j$.

Fix the first row as a reference row. Then consider the sequence $E_{a,j}:=D_{a,j}-D_{1,j}$ for $j \in [d]$. It must be that $E_{a,2} - E_{a,1} = 0$, and further for any $2 \le j \le d-1$, $E_{a,j-1} - 2E{a,j} + E_{a,j+1} = 0$. Therefore, $E_{a,j}$ is a constant for all values of $j$. Let this constant be $\rho_a$. Then it holds that $D_{a,j}=\rho_a+\gamma_j$ with $\gamma_j = D_{1,j}$.

Given the chosen values of $\rho_a$ and $\gamma_j$, we have that $T(Q)_{a,j}=2dA_{a,j}+\rho_a+\gamma_j$.

By the Birkhoff--von Neumann theorem~\cite{birkhoff1946tres}, any nonnegative integer matrix with all row and column sums equal to $n$ can be written as a sum of $n$ permutation matrices. Furthermore, the decomposition is constructible in polynomial time. Therefore, there exist $Hd$ permutation matrices that sum to produce $Q$. Since the occupancy matrix for a single ranking is a permutation matrix, one can construct a multiset of $Hd$ full rankings, $\mathcal{P}$, such that the occupancy matrix is equal to $Q$.

All entries of $Q^0$, the value $H$, and $n$ are clearly polynomially bounded because the entries of $A$ are, so $\mathcal{P}$ is of polynomial size and can be computed in polynomial time.

Therefore, the constructed set of rankings $\mathcal{P}$ and the values of $\rho_a$, $\gamma_j$ for all $a, j \in [d]$ obtained via this construction suffice to prove the lemma.
\end{proof}

\paragraph{The reduction. }

To complete the proof of~\autoref{thm:hardness}, we perform the following reduction.

Consider any instance of fair colorful weighted perfect matching on a complete bipartite graph with left vertices $U$, right vertices $W$, $|U|=|W|=d$, weights $w_{a,j}$, a coloring $\mathrm{col}\colon U\to[g]$, a distinguished set $Z\subseteq W$, and per-color bounds $\ell_q,u_q$ on the number of color-$q$ vertices matched into $Z$, and a target weight $T$. Further, let all edge weights $w_{a,j}$ be $0/1$. The fair colorful weighted perfect matching problem is known to be NP-Hard due to~\citet{chakraborty2026fairness}.  

Label $U$ as the candidate set $[d]$ and $W$ the position set $[d]$ such that $Z=\{1,\dots,k\}$. The fairness structure transfers directly. Let the groups be the color classes $G_q:=\{a\in U:\mathrm{col}(a)=q\}$, set the prefix length $k=|Z|$, and set the same fairness bounds $\ell_q,u_q$. 

As all edge weights are $0/1$, let $A_{a,j} = 1-w_{a,j}$. For any ranking $\sigma$ interpreted as a perfect matching between candidates and positions, 
\[
\sum_{a \in [d]} A_{a,\sigma(a)}=d-\sum_{a}w_{a,\sigma(a)},
\]
so maximizing matching weight is the same as minimizing the assignment cost of $A$. 

Apply~\autoref{lem:realize} to $A$ to obtain a multiset $\mathcal{P}$ of full rankings such that for any $\sigma$, we have 
\[
\obj(\sigma)=2d\sum_{a\in [d]}A_{a,\sigma(a)} + \sum_{a\in[d]}\rho_a+\sum_{j\in[d]}\gamma_j.
\]

Given the target weight $T$ for the matching instance, set the fair rank aggregation objective value ($\theta$) to be 
\[
2d(d-T) + \sum_{a\in[d]}\rho_a+\sum_{j\in[d]}\gamma_j.
\]

Then 
\[
\obj(\sigma)=2d\bigl(d-\sum_{a\in[d]}w_{a,\sigma(a)}\bigr) + \sum_{a\in[d]}\rho_a+\sum_{j\in[d]}\gamma_j\le\theta
\]
holds if and only if $\sum_{a\in[d]}w_{a,\sigma(a)}\ge T$. Therefore, a fair perfect matching of weight at least $T$ exists if and only if some $\sigma\in\mathcal{S}_d$ satisfies $\obj(\sigma)\le\theta$, and $\sigma$ satisfies the top-$k$ fairness constraints. Since the matching instance has $0/1$ weights, all quantities produced by~\autoref{lem:realize} are polynomially bounded and the reduction runs in polynomial time.

\paragraph{NP-hardness in the high-cost regime.}
The problem remains NP-hard even under the promise
\[
\opt=\Omega(nd^2),
\]
where \(n\) is the number of input rankings and \(d\) is the number of
candidates.  This follows from a simple padding argument applied to the
hard instances of Appendix~\ref{app:hardness}.

Fix any full ranking \(\rho\), and let
\[
\rho^{(1)},\ldots,\rho^{(d)}
\]
be its \(d\) cyclic shifts.  In this collection, every candidate appears
exactly once in every position.  Hence, for any output ranking \(\sigma\),
\begin{align*}
\sum_{s=1}^{d} F(\sigma,\rho^{(s)})
&=
\sum_{a\in[d]}\sum_{j=1}^{d}|\sigma(a)-j|\\
&=
\sum_{i=1}^{d}\sum_{j=1}^{d}|i-j|\\
&=
\frac{d(d^2-1)}{3}.
\end{align*}
Thus, one complete collection of cyclic shifts contributes exactly the
same quantity, \(\Theta(d^3)\), to every feasible output ranking.

Starting from an instance produced by our NP-hardness reduction, add
\(R\) copies of this collection, for a polynomially bounded value of
\(R\).  If the original objective is \(\operatorname{cost}(\sigma)\),
then the padded instance has objective
\[
\operatorname{cost}'(\sigma)
=
\operatorname{cost}(\sigma)
+
R\frac{d(d^2-1)}{3}.
\]
The added term is independent of \(\sigma\); therefore, the set of
optimal fair rankings is unchanged, and solving the padded instance
exactly also solves the original NP-hard instance.

The padding introduces \(Rd\) additional input rankings.  By choosing
\(R\) sufficiently large so that the padding dominates the original
number of inputs, the resulting number of rankings \(n'\) satisfies
\[
n'=\Theta(Rd),
\]
while every feasible ranking has cost at least
\[
R\frac{d(d^2-1)}{3}
=
\Omega(n'd^2).
\]
Consequently, exact fair rank aggregation remains NP-hard even on
instances satisfying
\[
\opt=\Omega(n'd^2).
\]

\section{Non-integrality of the natural LP Relaxation}
\label{app:lp}

Recall from the start of Section~\ref{sec:exact-aggregation-SF} that fair top-list aggregation reduces to a minimum-cost perfect matching between candidates and positions with additional prefix-count (fairness) constraints. The natural linear programming relaxation replaces the integral matching by a doubly stochastic matrix. Writing $x_{a,j}\in[0,1]$ for the (fractional) assignment of candidate $a$ to position $j$ and $f_q(\mathbf x):=\sum_{a\in G_q}\sum_{j\le k}x_{a,j}$ ($\mathbf x$ denotes the vector $\left(x_{a,j}\right)_{a,j}$) for the fractional count of group $G_q$ inside the top-$k$ prefix, the relaxation of the top-$k$ fair problem is
\begin{align}
    \min \quad &\sum_{a,j}c_{a,j}\,x_{a,j}\label{prob:natural_lp}\\
    \text{s.t.}\quad & \sum_{j}x_{a,j}=1\ \quad\forall a\in[d]\nonumber\\
    & \sum_{a}x_{a,j}=1\ \quad\forall j\in[d]\nonumber\\
    &\ell_q\le f_q(\mathbf x)\le u_q\ \quad\forall q\in [g]\nonumber\\
    & \mathbf x\ge 0.\nonumber
\end{align}
Without the fairness constraints, the feasible region is a Birkhoff polytope $\mathcal B_d$ whose vertices are the permutation matrices. Thus, an optimal ranking can be computed by solving the relaxation. It is therefore natural to ask whether the fairness constraints preserve this structure, in which case an LP-based exact algorithm would be available. We show that they do not. Even an instance with two groups already produces fractional vertices, that is, in the very regime where \autoref{thm:fair-top-k-SF} and \autoref{thm:fair-strict-SF} give an exact algorithm and where no hardness applies.

\begin{lemma}[Example of a Fractional Vertex]
\label{lem:frac-vertex}
There is an instance of problem \eqref{prob:natural_lp} with two groups whose feasible region has a fractional vertex.
\end{lemma}

\begin{proof}
Let $d=4$, $k=2$, and let the groups be $G_1=\{1,2\}$ and $G_2=\{3,4\}$ with $\ell_1=u_1=1$ and $\ell_2=0$, $u_2=2$. Consider the two rankings $\sigma=(1,2,3,4)$, which places both candidates of $G_1$ in the top-$2$ prefix, and $\tau=(3,4,2,1)$, which places none, so $f_1(P_\sigma)=2$ and $f_1(P_\tau)=0$, where for a ranking $\sigma\in S_d$, $P_\sigma\in\{0,1\}^{d\times d}$ denote its permutation matrix given by $(P_\sigma)_{a,j}=1$ iff $\sigma(a)=j$. Set $$x^\star:=\tfrac12(P_\sigma+P_\tau).$$ 
Then $x^\star\in\mathcal{B}_d$ and $f_1(x^\star)=\tfrac12(2+0)=1$, so $x^\star$ is a feasible solution of problem \eqref{prob:natural_lp}, and it is fractional.

It remains to show $x^\star$ is a vertex. It is well-known that the permutation matrices are adjacent on $\mathcal{B}_d$ if and only if the union of their supports forms a single cycle. Here the union of the supports is the edge set $\{(1,1),(2,2),(3,3),(4,4)\}\cup\{(3,1),(4,2),(2,3),(1,4)\}$, whose union is the single $8$-cycle $1{-}1{-}3{-}3{-}2{-}2{-}4{-}4{-}1$ on the bipartite candidate-position graph. Hence, the segment $E:=[P_\sigma,P_\tau]$ is an edge of $\mathcal{B}_d$ and $x^\star$ lies in its relative interior, implying that $E$ is the minimal face of $\mathcal B_d$ containing $x^\star$. Now, the feasible region of problem \eqref{prob:natural_lp} is $\mathcal{B}_d\cap\mathcal{H}$ with $\mathcal{H}:=\{x:f_1(x)=1\}$, and every face of $\mathcal{B}_d\cap\mathcal{H}$ is of the form $\mathcal{G}\cap\mathcal{H}$ for a face $\mathcal{G}$ of $\mathcal{B}_d$. Since the minimal face of $\mathcal{B}_d$ containing $x^\star$ is $E$ and the linear function $f_1$ takes the distinct values $2$ and $0$ at two endpoints of $E$, $f_1$ is nonconstant on $E$ and $E\cap\mathcal{H}=\{x^\star\}$ is a single point. Thus $\{x^\star\}$ is a zero-dimensional face, that is, a vertex.
\end{proof}

\begin{proposition}[Example of a Unique Fractional Optimum]
\label{prop:frac-lp}
There is an instance of fair top-list aggregation under the Spearman footrule distance whose LP relaxation \eqref{prob:natural_lp} has a unique optimum, and that optimum is fractional.
\end{proposition}

\begin{proof}
We first assign placement costs to the instance constructed in the proof of \autoref{lem:frac-vertex}. Define the $0/1$ matrix $A$ by $A_{a,j}=0$ on the eight pairs $\{(1,1),(2,2),(3,3),(4,4)\}\cup\{(3,1),(4,2),(2,3),(1,4)\}$, that is, on $\operatorname{supp}(P_\sigma)\cup\operatorname{supp}(P_\tau)$, and $A_{a,j}=1$ elsewhere. Under these costs, the LP optimum is $0$ and is attained uniquely at $x^\star$: the zero-cost face of $\mathcal{B}_d$ is the set of doubly stochastic matrices supported on the $8$-cycle $1{-}1{-}3{-}3{-}2{-}2{-}4{-}4{-}1$, which is exactly the segment $E=[P_\sigma,P_\tau]$, and intersecting with $\mathcal{H}$ leaves only $x^\star$. Every integral fair solution, on the other hand, has cost at least $1$ -- the only permutations supported on the cycle are $\sigma$ and $\tau$, both of which violate $\ell_1=u_1=1$, so any feasible ranking uses an edge of cost $1$.

Applying \autoref{lem:realize} to $A$ yields a polynomial-size profile of full rankings whose placement costs are $c_{a,j}=2d\,A_{a,j}+\rho_a+\gamma_j$, where the offset $\rho_a+\gamma_j$ is constant on the entire polytope. Passing from $A$ to the realized costs therefore shifts the objective of every feasible point of \eqref{prob:natural_lp} by the same constant $C_{\mathrm{add}}$ and rescales the $A$-part by $2d$, thus it preserves the optimal set. Hence the LP relaxation of the resulting footrule instance has value $C_{\mathrm{add}}$, attained uniquely at the fractional point $x^\star$, while every fair ranking has objective at least $C_{\mathrm{add}}+2d$. This proves the claim.
\end{proof}

\begin{remark}
    The construction extends to arbitrary $d$ by appending dummy candidates in an unconstrained (second) group, each with cost $0$ at its own diagonal position and $1$ elsewhere. The feasible region factors accordingly, and the fractional vertex persists.
\end{remark}

Note that the non-integrality appears already with $g=2$ and $b=1$, the regime in which \autoref{thm:fair-top-k-SF} and \autoref{thm:fair-strict-SF} are exact and the problem is polynomial-time solvable. The barrier to a simple LP-based exact algorithm is therefore not computational hardness but the failure of \eqref{prob:natural_lp} to be integral, which rules out obtaining an optimal fair ranking by rounding the relaxation directly. To overcome this, we adapt an algebraic technique previously used for the \emph{exact matching} problem~\cite{papadimitriou1982complexity, camerini1992random}. %

\section{Experimental Results}
We implement our algorithms of~\autoref{sec:exact-aggregation-SF} to verify that it indeed achieves the optimal solution, as compared to the approximation algorithm of~\cite{chakraborty2026fairness}. The code is implemented using Python 3.14 and can be found at the GitHub repository\footnote{https://github.com/Aussiroth/Fair-Aggregation-Algebraic-Methods}.

In particular, we run a small experiment on the football dataset used in~\cite{chakraborty2026fairness}, treating each of the 16 weeks as a separate instance of fair rank aggregation. We set $k = 15$, and set the fairness constraints on the group representation to be proportional to the group size. That is, if candidates in the first group form 40\% of the dataset, the fairness constraints require between $\lfloor 0.4k \rfloor$ and $\lceil 0.4k \rceil$ candidates from group 1 in the top-$k$ ranks. The approximation algorithm of~\cite{chakraborty2026fairness} returns a fair aggregate ranking that is not optimal on 4 of the 16 datasets, whereas our algorithm always returns an optimal fair aggregate ranking.